\documentclass[aps,prb,reprint,superscriptaddress,longbibliography,showkeys,floatfix]{revtex4-2}
\usepackage{graphicx,amsmath,amssymb,bm}
\usepackage[hidelinks]{hyperref}
\hypersetup{
  hidelinks,
  pdftitle={Spin-orbit coupling and phonon-driven charge order in the Kane-Mele-Holstein model},
  pdfauthor={Hongxing Liu and Tianxing Ma}
}

\begin{document}
\title{Spin-orbit coupling and phonon-driven charge order in the Kane--Mele--Holstein model}
\author{Hongxing Liu}
\author{Tianxing Ma}
\email{txma@bnu.edu.cn}
\affiliation{School of Physics and Astronomy, and Key Laboratory of Multiscale Spin Physics (Ministry of Education), Beijing Normal University, Beijing 100875, China}
\begin{abstract}
We use sign-problem-free determinant quantum Monte Carlo with dynamical phonons to study the competition between quantum spin Hall (QSH) topology and phonon-driven charge order in the half-filled Kane--Mele--Holstein model on the honeycomb lattice.
We find that increasing intrinsic spin-orbit coupling shifts the finite-size crossings of the staggered charge correlation ratio to stronger electron-phonon coupling.
At \(\lambda_{\mathrm{SOC}}/t=0.20\), this ratio and the coupling derivative of the grand potential sharpen with system size, consistent with a possible first-order transition.
Across the same coupling range, a bulk Green-function spin Chern marker decreases and the low-energy helical edge signature is lost.
We also show that paired \(\pi\) fluxes enhance local charge and pair fluctuations on the QSH side, whereas these enhancements are strongly suppressed in the charge-ordered regime.
Our results link the growth of staggered charge correlations to the loss of QSH signatures on the accessible lattices.
\end{abstract}
\maketitle

\section{Introduction}

The interplay between symmetry-protected band topology and spontaneous symmetry-breaking order is a central theme in correlated quantum materials~\cite{hasanColloquiumTopologicalInsulators2010,qiTopologicalInsulatorsSuperconductors2011,rachelInteractingTopologicalInsulators2018}.
While electronic repulsion often destabilizes topological insulators through magnetic or Mott transitions~\cite{hohenadlerCorrelationEffectsTwodimensional2013}, electron-phonon coupling offers a ubiquitous, time-reversal-preserving route to competing charge order via quantum lattice fluctuations.
On the honeycomb lattice, intrinsic spin-orbit coupling (SOC) realizes the Kane--Mele quantum spin Hall (QSH) insulator with a topological bulk gap and helical edge states~\cite{kaneQuantumSpinHall2005,kane$Z_2$TopologicalOrder2005}, whereas a staggered sublattice density imbalance preserves time reversal while generating a trivial Semenoff-type mass~\cite{semenoffCondensedmatterSimulationThreedimensional1984a}.
Although a weak static imbalance can coexist with QSH topology, a sufficiently strong sublattice potential drives the system into a topologically trivial insulator.
When this imbalance instead emerges spontaneously from coupling to dynamical phonons, determining how the onset of charge order relates to the loss of the helical edge states becomes a nontrivial many-body problem.

In the half-filled Kane--Mele--Hubbard model, electronic repulsion drives an antiferromagnetic Mott transition~\cite{hohenadlerCorrelationEffectsQuantum2011,zhengParticleholeSymmetryInteraction2011}.
By contrast, lattice vibrations can renormalize a Dirac gap even without symmetry breaking~\cite{garatePhononInducedTopologicalTransitions2013}, while local Holstein phonons can drive a competing order by favoring excess charge on one sublattice.
In the half-filled honeycomb Holstein model~\cite{holsteinStudiesPolaronMotion1959}, determinant quantum Monte Carlo (DQMC) studies establish a finite critical coupling for staggered charge-density-wave (CDW) order due to the vanishing Dirac density of states~\cite{zhangChargeOrderHolstein2019,chenChargedensitywaveTransitionsDirac2019}.
Related Holstein studies have further examined how doping, Hubbard repulsion, and lattice geometry tune CDW, pairing, and magnetic correlations~\cite{yingChargeDensityWave2024,costaMagnetismChargeOrder2021,johnstonDeterminantQuantumMonte2013,bradleyChargeOrderKagome2023}.
Experiments on kagome metals $A$V$_3$Sb$_5$ and the semimetal (TaSe$_4$)$_2$I illustrate the broader interest in charge ordering in materials with topological bands~\cite{jiangUnconventionalChiralCharge2021,shiChargedensitywaveTopologicalSemimetal2021}.

In the anti-adiabatic limit, local Holstein coupling generates an effective electronic attraction~\cite{chenChargedensitywaveTransitionsDirac2019}, and polaron studies have shown that lattice dressing can modify band topology~\cite{islamElectronphononCouplingInduced2024,bhattacharyyaHolsteinPolaronPseudospin12024a}.
In the spinless Haldane model, Cangemi \textit{et al.} found that charge--phonon coupling can destroy the Chern insulating phase~\cite{cangemiTopologicalQuantumTransition2019}.
Subsequent DQMC work on the Haldane--Holstein model reported a first-order transition into a staggered CDW~\cite{sousa-juniorRealSpaceTopologyCharge2026a}.
A separate cluster-perturbation study of the half-filled Kane--Mele model with local phonons reported a gap closing and reopening at \(M\)~\cite{cangemiTopologicalPhaseTransition2019}.
Other recent works have investigated the interplay of Holstein phonons with Rashba SOC~\cite{sankarInterplayElectronphononInteraction2025,faundezTwodimensionalRashbaHolsteinModel2026}.
It therefore remains an open question how intrinsic SOC shifts the coupling scale for spontaneous charge order, and whether bulk, edge, and flux-core probes lose their QSH signatures over the same coupling range.

Here we address these questions in the half-filled Kane--Mele--Holstein model using sign-problem-free finite-temperature DQMC with dynamical phonons.
We find that Kane--Mele SOC directly opposes Holstein-driven staggered charge order, monotonically shifting finite-size CDW crossings to stronger coupling and leading at strong SOC to sharp, size-steepening changes suggestive of a first-order transition between two gapped insulators.
The bulk Green-function marker decreases across this range, while the edge midpoint spectral weight and its momentum-resolved spin contrast are strongly suppressed.
In parallel, local responses to paired \(\pi\) fluxes~\cite{qiSpinChargeSeparationQuantum2008,ranSpinChargeSeparatedSolitons2008} exhibit charge- and pair-dominated weak-coupling enhancements that collapse once staggered charge order develops.
Together these observables allow us to compare the onset of staggered charge correlations with the loss of QSH signatures in a model with dynamical phonons and exact time-reversal symmetry.

\section{Model and Method}

\begin{figure}[!tbp]
\centering
\includegraphics[width=3.4in]{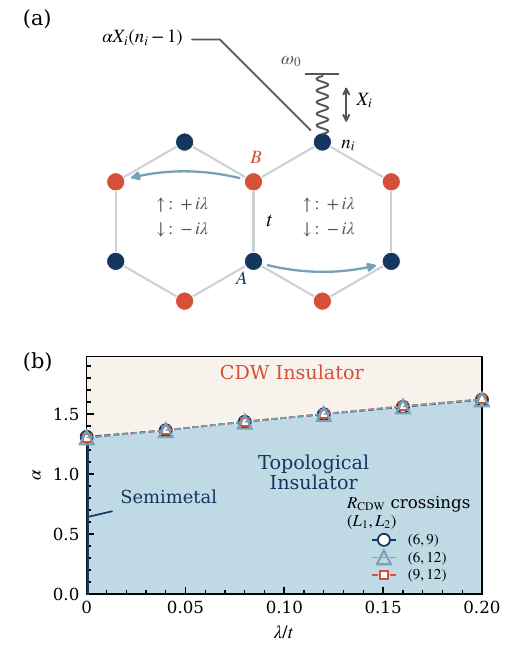}
\caption{\label{fig:model-overview}Kane--Mele--Holstein model and overview of insulator transition. (a) Honeycomb lattice with sublattices \(A\) and \(B\), nearest-neighbor hopping \(t\), and spin-dependent next-nearest-neighbor hopping \(i\lambda\nu_{ij}s_\sigma\). The curved arrows select bonds with \(\nu_{ij}=+1\). Along these arrows, \(\uparrow\) and \(\downarrow\) have amplitudes \(+i\lambda\) and \(-i\lambda\), respectively. At the labeled site the electron density \(n_i\) couples to the local phonon displacement \(X_i\) through \(\alpha X_i(n_i-1)\). (b) Finite-size intersections of \(R_{\mathrm{CDW}}\) curves for the indicated size pairs with \(\beta=2L\). Dashed lines connect interpolated crossings as guides to the eye. The semimetal label applies to \(\lambda=0\). At nonzero \(\lambda\), the shading identifies schematic regimes and the intersections locate charge ordering on finite lattices.}
\end{figure}

On the two-sublattice honeycomb lattice shown in Fig.~\ref{fig:model-overview}(a), the Kane--Mele--Holstein Hamiltonian~\cite{kaneQuantumSpinHall2005,holsteinStudiesPolaronMotion1959} reads
\begin{equation}
\begin{aligned}
H
&=
-t \sum_{\langle i j\rangle,\sigma}
\left(
c_{i\sigma}^{\dagger} c_{j\sigma}^{\phantom{\dagger}}
+ \text{H.c.}
\right)
-\mu \sum_{i,\sigma} n_{i\sigma}^{\phantom{\dagger}}
\\
&\quad
+i\lambda
\sum_{\langle\!\langle i j\rangle\!\rangle,\sigma}
\nu_{ij}^{\phantom{\dagger}}\, s_{\sigma}^{\phantom{\dagger}}\,
c_{i\sigma}^{\dagger} c_{j\sigma}^{\phantom{\dagger}}
\\
&\quad
+ \sum_i \left( \frac{P_{i}^{2}}{2M} + \frac{1}{2}M \omega_{0}^{2} X_{i}^{2} \right)
+\alpha \sum_{i,\sigma}
\left(n_{i\sigma}^{\phantom{\dagger}} - \tfrac{1}{2}\right) X_i^{\phantom{\dagger}},
\end{aligned}
\label{eq:H}
\end{equation}
where $c_{i\sigma}^{\dagger}$ creates an electron of spin $\sigma$ on site $i$, $n_{i\sigma}=c_{i\sigma}^{\dagger}c_{i\sigma}$, $n_i=\sum_{\sigma}n_{i\sigma}$, $s_{\uparrow}=+1$, and $s_{\downarrow}=-1$.
The nearest-neighbor sum $\langle ij\rangle$ counts each undirected bond once with hopping $t$, while the directed next-nearest-neighbor (NNN) sum $\langle\!\langle ij\rangle\!\rangle$ encodes Kane--Mele SOC of strength $\lambda\equiv\lambda_{\mathrm{SOC}}$ with chirality factor $\nu_{ij}=-\nu_{ji}=\pm1$, as illustrated in Fig.~\ref{fig:model-overview}(a).
The last two terms describe dispersionless local phonons of mass $M$ and bare frequency $\omega_0$ coupled linearly with strength $\alpha$ to the electron density in particle-hole symmetric form, $\alpha\sum_i(n_i-1)X_i$.

We set $\hbar=k_B=1$ and fix $t=M=\omega_0=1$ throughout.
At half filling, $N_s^{-1}\sum_i\langle n_i\rangle=1$, particle-hole symmetry pins $\mu=0$.
We express the phonon-mediated attraction in hopping units as $g=\alpha^2/(M\omega_0^2 t)$, which reduces to $g=\alpha^2$ in our units.
All scans use the bare coupling $\alpha$ on the horizontal axis.
In the noninteracting limit, nonzero SOC opens a direct Dirac-point gap $\Delta_K=6\sqrt{3}|\lambda|$ and produces a QSH topological insulator~\cite{kaneQuantumSpinHall2005}, whereas at $\lambda=0$ the half-filled honeycomb lattice remains a Dirac semimetal at weak Holstein coupling~\cite{zhangChargeOrderHolstein2019}.

\subsection{Determinant quantum Monte Carlo and data scope}

All simulations were performed with the Algorithms for Lattice Fermions (ALF) package~\cite{assaadALFAlgorithmsLattice2022} using finite-temperature DQMC~\cite{blankenbeclerMonteCarloCalculations1981a} with continuous phonon displacement fields and hybrid Monte Carlo (HMC) sampling~\cite{duaneHybridMonteCarlo1987,cohen-steadFastScalableQuantum2022}.
After Trotter discretization and integrating out the fermions, the partition function reads~\cite{johnstonDeterminantQuantumMonte2013}
\begin{equation}
Z=\mathcal C\int\mathcal D X\,e^{-S_b[X]}
\det M_\uparrow[X]\det M_\downarrow[X],
\label{eq:dqmc_partition}
\end{equation}
where \(X_{i,\ell}\) is the real phonon displacement at site \(i\) and imaginary-time slice \(\ell\), \(\mathcal C>0\) is a normalization constant, \(M_\sigma\) is the fermion matrix for spin \(\sigma\), and the real bosonic action \(S_b\) combines the phonon action with the linear shift \(-\alpha\Delta\tau\sum_{i,\ell}X_{i,\ell}\) from \(\alpha(n_i-1)X_i\).
Because the Holstein coupling enters as a real, spin-independent on-site potential \(\alpha X_{i,\ell}\) while the Kane--Mele hopping matrices are complex conjugates between the two spins, \(M_\downarrow[X]=M_\uparrow[X]^*\) and the sampling weight \(e^{-S_b[X]}|\det M_\uparrow[X]|^2\geq0\) is strictly non-negative.
The model is therefore free of a fermion sign or phase problem, as in the half-filled Kane--Mele--Hubbard model~\cite{zhengParticleholeSymmetryInteraction2011} and in contrast to the time-reversal-broken Haldane--Holstein model~\cite{sousa-juniorRealSpaceTopologyCharge2026a}. Long autocorrelation times near ordering transitions can still limit sampling~\cite{cohen-steadFastScalableQuantum2022,luNetworkInitializedMonteCarlo2022}.

Unless stated otherwise, we use \(\Delta\tau=0.05\) and \(N_t=6\) HMC molecular-dynamics steps per trajectory.
For periodic boundary conditions (PBC), we simulate \(N_s=2L^2\) lattices with \(L=6,9,12\) across \(\lambda_{\mathrm{SOC}}=0,0.04,0.08,0.12,0.16,0.20\), focusing in detail on \(\lambda_{\mathrm{SOC}}=0.20\).
At \(\lambda_{\mathrm{SOC}}=0.20\), we additionally perform simulations under open boundary conditions (OBC) at \(L=12\) for three couplings across the transition window, paired-\(\pi\)-flux PBC simulations at \(L=9\), and cylinder simulations with \(L_1=L_2=12\) and \(N_t=8\) that are open along \(\mathbf a_1\) and periodic without twist along \(\mathbf a_2\).
In all geometries we follow \(\beta=2L\), matching the \(z=1\) aspect ratio of the zero-SOC Dirac--CDW transition~\cite{chenChargedensitywaveTransitionsDirac2019} and providing a consistent low-temperature trajectory at nonzero SOC without presupposing a continuous transition.

\subsection{Correlation and single-particle observables}

To characterize staggered CDW order, we define the unit-cell density imbalance \(\rho_{\mathbf R}=n_{\mathbf R A}-n_{\mathbf R B}\), its structure factor~\cite{chenChargedensitywaveTransitionsDirac2019}
\begin{equation}
S_{\mathrm{CDW}}(\mathbf q)=\frac{1}{L^2}
\sum_{\mathbf R,\mathbf R'}e^{i\mathbf q\cdot(\mathbf R-\mathbf R')}
\langle\rho_{\mathbf R}\rho_{\mathbf R'}\rangle,
\label{eq:cdw_structure}
\end{equation}
and the correlation ratio~\cite{zhangChargeOrderHolstein2019,chenChargedensitywaveTransitionsDirac2019}
\begin{equation}
R_{\mathrm{CDW}}=1-\frac{S_{\mathrm{near}}}{S_0},
\label{eq:cdw_ratio}
\end{equation}
where \(S_0=S_{\mathrm{CDW}}(\mathbf0)\), corresponding to the squared order parameter \(m_e^2=S_0/(4L^2)\), and \(S_{\mathrm{near}}\) averages \(S_{\mathrm{CDW}}(\mathbf q)\) over the six nearest nonzero momenta to \(\Gamma\).

We also monitor the normalized electron-phonon interaction energy,
\begin{equation}
v_\alpha=\frac{1}{N_s}\left\langle\sum_i(n_i-1)X_i\right\rangle
=\frac{\langle H_{e\text{-ph}}\rangle}{\alpha N_s}\quad (\alpha\ne0),
\label{eq:coupling_response}
\end{equation}
where \(H_{e\text{-ph}}\) is the last term in Eq.~\eqref{eq:H}. By the finite-temperature Hellmann--Feynman theorem~\cite{ponsHellmannFeynmanFiniteTemperature2020}, \(v_\alpha=N_s^{-1}\partial\Phi_{\mathrm G}/\partial\alpha\) is the coupling derivative of the grand potential \(\Phi_{\mathrm G}=-T\ln\operatorname{Tr}e^{-\beta H}\).

To probe single-particle topology, we construct an equal-time Green-function-based spin Chern marker from \(G_{ij,\sigma}=\langle c_{i\sigma}c^\dagger_{j\sigma}\rangle\)~\cite{biancoMappingTopologicalOrder2011,shengQuantumSpinhallEffect2006,prodanRobustnessSpinchernNumber2009,bauTheoryLocal$mathbbZ_2$2024,sousa-juniorRealSpaceTopologyCharge2026a}.
Using sample-centered planar position operators \(\hat x_c=\hat x-\bar x I\) and \(\hat y_c=\hat y-\bar y I\), we define the spin-resolved local weight
\begin{equation}
\begin{aligned}
F_\sigma(i)=4\pi\,\mathrm{Im}\bigl[&G_\sigma\hat x_c(I-G_\sigma)\hat y_c G_\sigma\\
&-G_\sigma\hat y_c(I-G_\sigma)\hat x_c G_\sigma\bigr]_{ii}
\end{aligned}
\label{eq:softg_sector}
\end{equation}
and the site-resolved spin Chern marker
\begin{equation}
C_s(i)=-\frac{F_\uparrow(i)-F_\downarrow(i)}{2A_{\mathrm{cell}}},
\label{eq:spin_marker}
\end{equation}
with unit-cell area \(A_{\mathrm{cell}}=\sqrt3/2\), which approaches \(+1\) in the bulk of a noninteracting QSH insulator.
Under PBC, we evaluate the central-cell average \(C_s^{\mathrm{PBC}}=\frac12\sum_{i\in\mathcal C_0}C_s(i)\) over the two sites in the central unit cell \(\mathcal C_0\) at \((\lfloor L/2\rfloor,\lfloor L/2\rfloor)\), whereas under OBC we map \(C_s(i)\) across all sites and average over a central \(3\times3\)-cell window.
At finite temperature, and generally in an interacting ground state, the equal-time Green matrix need not be a projector~\cite{meloTopologicalMarkerApproach2023,hannukainenInteractingLocalTopological2024}.
We therefore use \(C_s\) as a nonquantized diagnostic of one-particle correlations rather than a direct measure of the interacting \(\mathbb{Z}_2\) index~\cite{heTopologicalInvariantsInteracting2016,maiTopologicalPhaseTransition2024a}.
Under PBC the planar coordinates have a seam, so we report the central-cell value for the coordinate convention specified above.

We estimate the spin-averaged zero-energy local density of states (LDOS) from the imaginary-time Green function \(G_{ij,\sigma}(\tau)=\langle c_{i\sigma}(\tau)c_{j\sigma}^\dagger(0)\rangle\) for \(0<\tau<\beta\), evaluated at \(\tau=\beta/2\)~\cite{trivediDeviationsFermiliquidBehavior1995},
\begin{equation}
\widetilde A_i(0)=\frac{\beta}{2\pi}\,\operatorname{Re}\sum_\sigma G_{ii,\sigma}(\beta/2),
\label{eq:midpoint_ldos}
\end{equation}
which integrates local spectral weight within an energy window of order \(T\) around the chemical potential and approximates the zero-energy LDOS when the spectrum is smooth on that scale.

On the cylinder, parallel momentum \(k=2\pi m/L_2\) along the periodic edge gives direct access to helical edge modes~\cite{hohenadlerCorrelationEffectsQuantum2011,zhengParticleholeSymmetryInteraction2011}.
For the outermost left-edge \(A\) orbital \(e\), with \(c_{ek\sigma}=L_2^{-1/2}\sum_y e^{-iky}c_{ey\sigma}\) and \(y\) indexing unit cells along \(\mathbf a_2\), we measure
\begin{equation}
G_{e\sigma}(k,\tau)=\langle c_{ek\sigma}(\tau)c_{ek\sigma}^\dagger(0)\rangle,\quad 0<\tau<\beta,
\label{eq:cylinder-green}
\end{equation}
along with the dimensionless spin-averaged midpoint \(\overline G_e(k,\beta/2)=\frac12\sum_\sigma\operatorname{Re}G_{e\sigma}(k,\beta/2)\), defined without the \(\beta/\pi\) prefactor of Eq.~\eqref{eq:midpoint_ldos}, and the spin contrast \(D(k,\tau)=\operatorname{Re}[G_{e\uparrow}(k,\tau)-G_{e\downarrow}(k,\tau)]\).
Uncertainties for cylinder edge observables are estimated by jackknife resampling across independent Markov chains.

\subsection{Local response to paired \texorpdfstring{\(\pi\)}{pi} fluxes}

To probe the bulk QSH state without introducing open boundaries, we examine the local response to inserted magnetic \(\pi\) fluxes.
Threading a \(\pi\) flux through a honeycomb plaquette multiplies the hopping phase around the hexagon by \(-1\).
Because time reversal maps \(\pi\) to \(-\pi\), which is equivalent modulo \(2\pi\), this flux preserves time-reversal symmetry and keeps the DQMC sampling sign-free while binding localized midgap excitations in a QSH bulk~\cite{qiSpinChargeSeparationQuantum2008,ranSpinChargeSeparatedSolitons2008}.
On the periodic lattice, we insert a pair of \(\pi\) fluxes through two hexagons via real Peierls factors along a branch cut so that the net flux vanishes modulo \(2\pi\)~\cite{assaadTopologicalInvariantQuantum2013}, and compare each six-site core \(\Omega\) with \(N_\Omega=6\) against an independently sampled zero-flux ensemble.

An ideal flux-bound Kramers orbital accommodates singly occupied states carrying spin as well as empty and doubly occupied states carrying local charge.
To resolve which channel is favored by phonon-mediated attraction, we simultaneously measure the core spin \(S_\Omega^z=\frac12\sum_{i\in\Omega}(n_{i\uparrow}-n_{i\downarrow})\), the uniform total core charge \(Q_\Omega=\sum_{i\in\Omega}(n_i-1)\), which sums all six core sites with equal signs and is distinct from the staggered sublattice imbalance of CDW order, and the onsite singlet-pair operator \(\Delta_\Omega=\sum_{i\in\Omega}c_{i\downarrow}c_{i\uparrow}\).
Their per-site susceptibilities are defined as
\begin{equation}
\begin{aligned}
\frac{\chi_{\Omega\Omega}^{AA}}{N_\Omega}&=\frac{1}{N_\Omega}\int_0^\beta d\tau\,
\bigl[\langle A_\Omega(\tau)A_\Omega(0)\rangle-\langle A_\Omega\rangle^2\bigr],\\
\frac{\chi_{\Omega\Omega}^{\mathrm{pair},+}}{N_\Omega}&=\frac{1}{N_\Omega}\int_0^\beta d\tau\,
\langle\Delta_\Omega(\tau)\Delta_\Omega^\dagger(0)\rangle,
\end{aligned}
\label{eq:core_susceptibility}
\end{equation}
yielding \(\chi_{\Omega\Omega}^{zz}/N_\Omega\), \(\chi_{\Omega\Omega}^{QQ}/N_\Omega\), and \(\chi_{\Omega\Omega}^{\mathrm{pair},+}/N_\Omega\), where the pairing susceptibility probes local pair fluctuations without implying superconducting order.
We also evaluate the dimensionless core midpoint Green function \(\overline G_\Omega(\beta/2)=(2N_\Omega)^{-1}\sum_{i\in\Omega,\sigma}G_{ii,\sigma}(\beta/2)\), defined without the \(\beta/\pi\) prefactor, and report the flux-induced contrast \(\Delta_\pi O=O_\pi-O_0\).
Because the two cores belong to the same sample and the noncontractible Wilson loops change from \((+1,+1)\) to \((-1,-1)\) upon flux insertion, the two cores are correlated and \(\Delta_\pi O\) can contain a finite-torus background beyond the purely local response.

\section{Results}
\label{sec:results}

\subsection{Charge correlations and spin Chern marker}

\begin{figure}[!tbp]
\centering
\includegraphics[width=3.4in]{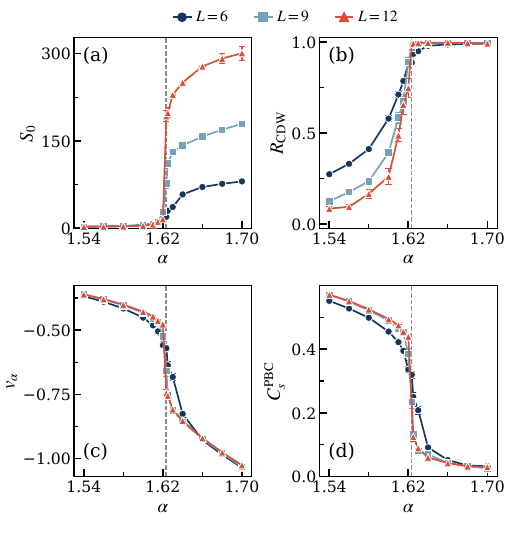}
\caption{\label{fig:strong-soc}PBC observables versus \(\alpha\) at \(\lambda_{\mathrm{SOC}}=0.20\): (a) CDW structure factor \(S_0\), (b) correlation ratio \(R_{\mathrm{CDW}}\), (c) normalized electron-phonon interaction energy \(v_\alpha\), and (d) central-cell Green-function spin Chern marker \(C_s^{\mathrm{PBC}}\). We use \(L=6,9,12\), \(\beta=2L\). Vertical gray dashed lines mark the \(L=9,12\) crossing of \(R_{\mathrm{CDW}}\) as a common finite-size reference.}
\end{figure}

Figure~\ref{fig:model-overview}(b) summarizes the evolution of the finite-size CDW crossings as a function of spin-orbit coupling.
For all three lattice-size pairs, the intersections of \(R_{\mathrm{CDW}}\) shift monotonically to stronger Holstein coupling \(\alpha\) as \(\lambda_{\mathrm{SOC}}\) increases from \(0\) to \(0.20\).
At zero SOC, the finite-size crossings lie at \(\alpha\simeq1.30\text{--}1.31\), or \(g\simeq1.69\text{--}1.72\) in our convention.
A finite coupling threshold is consistent with earlier honeycomb Holstein simulations at \(\omega_0=t\)~\cite{zhangChargeOrderHolstein2019,chenChargedensitywaveTransitionsDirac2019}.
At \(\lambda_{\mathrm{SOC}}=0.20\), the crossings move to \(\alpha\approx1.62\), corresponding to \(g\approx2.63\).
Across the entire SOC range, the spread among the three size pairs remains small compared with the overall SOC-induced upward shift, indicating that the suppression of CDW ordering by SOC is robust against finite-size effects.
Each crossing is obtained from piecewise-linear interpolation of the measured mean curves without thermodynamic extrapolation, and thus provides a finite-size estimate of the transition region rather than a precise thermodynamic phase boundary.

To examine the transition behavior in more detail, Fig.~\ref{fig:strong-soc} shows the finite-size evolution of the charge correlations, interaction energy, and spin Chern marker at \(\lambda_{\mathrm{SOC}}=0.20\).
As shown in Figs.~\ref{fig:strong-soc}(a) and \ref{fig:strong-soc}(b), on the weak-coupling side for \(\alpha\lesssim1.60\), the CDW structure factor \(S_0\) remains small and nearly independent of lattice size, whereas the correlation ratio \(R_{\mathrm{CDW}}\) decreases systematically with increasing \(L\), consistent with short-range charge correlations in the disordered regime.
On the strong-coupling side for \(\alpha\gtrsim1.63\), \(S_0\) grows rapidly with lattice size and scales approximately with the system area \(L^2\), so that the squared order parameter \(m_e^2=S_0/(4L^2)\) approaches a nearly size-independent finite value, while \(R_{\mathrm{CDW}}\) increases with \(L\) toward unity.
This behavior signals the development of long-range staggered CDW correlations.
Across the narrow coupling interval around the \(L=9,12\) crossing near \(\alpha\approx1.623\), \(S_0\) and \(R_{\mathrm{CDW}}\) rise abruptly and the normalized interaction energy \(v_\alpha\) drops sharply, with all three observables steepening markedly as \(L\) increases in Figs.~\ref{fig:strong-soc}(a)--\ref{fig:strong-soc}(c).
Since \(v_\alpha=N_s^{-1}\partial\Phi_{\mathrm G}/\partial\alpha\) represents the coupling derivative of the grand potential, this concurrent step-like change is suggestive of a first-order transition, although finite lattice sizes and slow Monte Carlo sampling near the transition prevent a definitive determination of the transition order.

In Fig.~\ref{fig:strong-soc}(d), the PBC Green-function spin Chern marker \(C_s^{\mathrm{PBC}}\) decreases rapidly over the same coupling window from about \(0.57\) at \(\alpha=1.54\) to small values near \(0.03\) in the strong-CDW regime.
As with the charge observables, the suppression of \(C_s^{\mathrm{PBC}}\) becomes noticeably steeper as the lattice size increases from \(L=6\) to \(L=12\).
Although this drop occurs in the immediate vicinity of the \(L=9,12\) \(R_{\mathrm{CDW}}\) crossing marked by the vertical dashed line, \(C_s^{\mathrm{PBC}}\) is a nonquantized bulk diagnostic evaluated from an independent Green-function data set.
The dashed line therefore serves only as a common finite-size CDW reference rather than implying an established shared thermodynamic transition point.

\subsection{Cylinder edge and open-boundary spatial maps}

\begin{figure}[!tbp]
\centering
\includegraphics[width=3.4in]{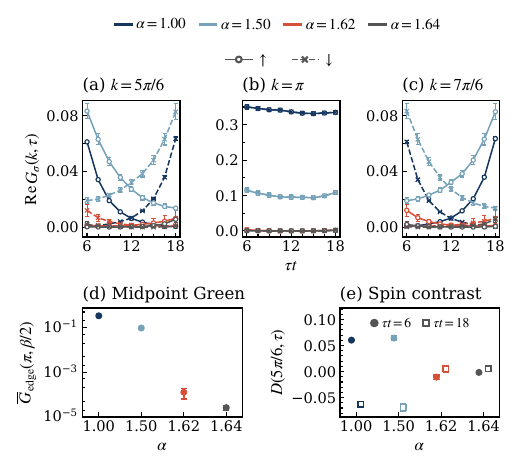}
\caption{\label{fig:cylinder-edge}Spin-resolved Green functions on the left edge of a cylinder at \(L_1=L_2=12\), \(\beta=24\), and \(\lambda_{\mathrm{SOC}}=0.20\). Panels (a)--(c) show \(\operatorname{Re}G_{e\sigma}(k,\tau)\) at \(k=5\pi/6,\pi,7\pi/6\) for \(\alpha=1.00,1.50,1.62,1.64\). Panel (d) gives the spin-averaged edge midpoint at \(k=\pi\) on a log scale. Panel (e) gives \(D(k,\tau)=\operatorname{Re}[G_{e\uparrow}(k,\tau)-G_{e\downarrow}(k,\tau)]\) at \(k=5\pi/6\) for \(\tau t=6,18\). Couplings on the lower axes are equally spaced discrete points. Bars give one jackknife standard error, with the same chain omitted from both spins.}
\end{figure}

Because \(C_s^{\mathrm{PBC}}\) is a nonquantized bulk diagnostic, we next test the fate of the QSH state directly with boundary-sensitive probes at \(\lambda_{\mathrm{SOC}}=0.20\).
Figure~\ref{fig:cylinder-edge} tracks the spin-resolved single-particle Green function along the left edge of the \(L_1=L_2=12\) cylinder.
In the spectral representation \(G_{e\sigma}(k,\tau)=\int d\omega\,A_{e\sigma}(k,\omega)e^{-\tau\omega}/(1+e^{-\beta\omega})\), early imaginary times \(\tau<\beta/2\) emphasize spectral weight at \(\omega>0\) above the chemical potential, whereas late times \(\tau>\beta/2\) emphasize weight at \(\omega<0\) below it.
As shown in Figs.~\ref{fig:cylinder-edge}(a)--\ref{fig:cylinder-edge}(c) and \ref{fig:cylinder-edge}(e), at weak couplings \(\alpha=1.00\) and \(1.50\), the edge Green function at \(k=5\pi/6\) is larger for spin up at \(\tau t=6\) and for spin down at \(\tau t=18\), while at \(k=7\pi/6\) this spin ordering reverses at each time and at \(k=\pi\) the two spin channels coincide.
Time reversal relates opposite spins at \(k\) and \(2\pi-k\) and enforces spin degeneracy at \(k=\pi\).
In addition, the edge midpoint weight at \(k=\pi\) in Fig.~\ref{fig:cylinder-edge}(d) is orders of magnitude larger than the cylinder-center value at the same momentum (not shown).
Together with the reversal of the spin contrast between early and late imaginary times, this is consistent with a low-energy helical edge branch near \(k=\pi\).

Upon entering the charge-ordering regime at \(\alpha=1.62\), Fig.~\ref{fig:cylinder-edge}(d) shows that \(\overline G_e(\pi,\beta/2)\) drops by nearly three orders of magnitude relative to \(\alpha=1.50\), falls further at \(\alpha=1.64\), and no longer exceeds the cylinder-center reference.
Over the same couplings, the pronounced antisymmetric spin contrast \(D(5\pi/6,\tau)\) observed on the weak-coupling side collapses to small residual fluctuations in Fig.~\ref{fig:cylinder-edge}(e).
Thus, by \(\alpha=1.62\) the cylinder no longer resolves the low-energy helical signature seen on the weak-coupling side.

\begin{figure}[!tbp]
\centering
\includegraphics[width=3.4in]{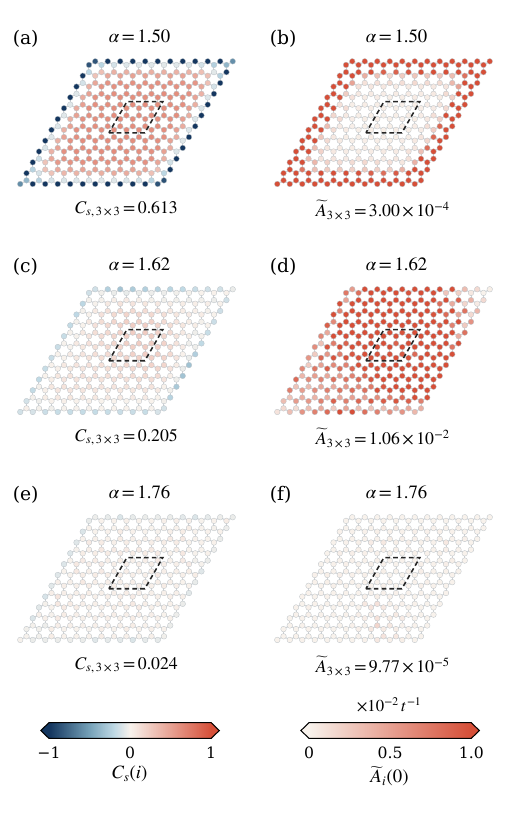}
\caption{\label{fig:obc-realspace}OBC maps of the real-space Green-function spin Chern marker (left column) and estimated LDOS \(\widetilde A_i(0)\) (right column). Rows correspond to \(\alpha=1.50,1.62,1.76\), from top to bottom. Parameters are \(L=12\), \(\beta=24\), and \(\lambda_{\mathrm{SOC}}=0.20\). The dashed box marks the central \(3\times3\)-cell window, whose site mean is printed below each panel.}
\end{figure}

To complement this momentum-resolved edge probe with a full real-space picture across the transition, Fig.~\ref{fig:obc-realspace} maps the local Green-function spin Chern marker \(C_s(i)\) and the estimated zero-energy LDOS \(\widetilde A_i(0)\) on the fully open \(L=12\) sample at \(\lambda_{\mathrm{SOC}}=0.20\).
As shown in Fig.~\ref{fig:obc-realspace}(a), at weak coupling \(\alpha=1.50\), \(C_s(i)\) is nearly uniform and positive in the interior while taking opposite-sign values along the outer boundary, a bulk--boundary profile characteristic of real-space topological markers on finite open lattices~\cite{biancoMappingTopologicalOrder2011,bauTheoryLocal$mathbbZ_2$2024}.
Correspondingly, Fig.~\ref{fig:obc-realspace}(b) shows that the estimated LDOS \(\widetilde A_i(0)\) is strongly enhanced around the open boundary and suppressed in the gapped bulk.

As \(\alpha\) increases to \(1.62\) and \(1.76\) in Figs.~\ref{fig:obc-realspace}(c) and \ref{fig:obc-realspace}(e), the bulk--boundary contrast in \(C_s(i)\) fades rapidly and the central \(3\times3\)-cell mean drops monotonically from \(0.613\) to \(0.205\) and \(0.024\).
Over the same couplings, Figs.~\ref{fig:obc-realspace}(d) and \ref{fig:obc-realspace}(f) show a marked spatial redistribution of the low-energy local spectral weight. At \(\alpha=1.62\), the boundary enhancement disappears while the central-window mean rises from \(3.00\times10^{-4}\) to \(1.06\times10^{-2}\,t^{-1}\), and at \(\alpha=1.76\) the spectral weight is strongly suppressed throughout the entire sample, with \(\widetilde A_{3\times3}=9.77\times10^{-5}\,t^{-1}\), consistent with a bulk-gapped staggered CDW insulator.
At \(\alpha=1.62\), the open-sample interior still retains appreciable low-energy weight even though the cylinder edge signal at \(k=\pi\) is already suppressed, reflecting the fact that the two measurements probe different spatial regions and momentum averages.

\subsection{Response to paired \texorpdfstring{\(\pi\)}{pi} fluxes}

\begin{figure}[!tbp]
\centering
\includegraphics[width=3.4in]{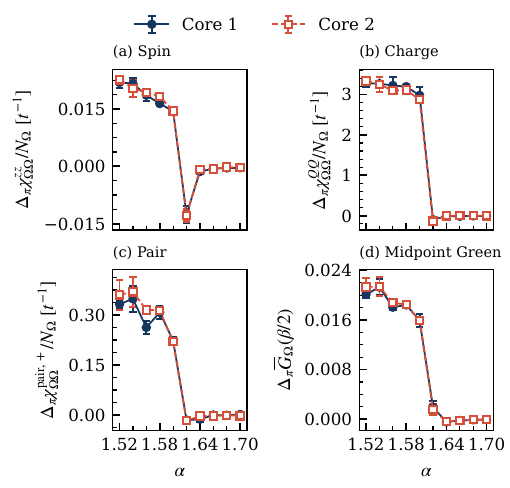}
\caption{\label{fig:pi-response}Differences \(\Delta_\pi O=O_\pi-O_0\) at two six-site cores for paired \(\pi\) fluxes at \(L=9\), \(\beta=18\), and \(\lambda_{\mathrm{SOC}}=0.20\). The ten couplings span \(\alpha=1.52\)--\(1.70\) in steps of \(0.02\). Panels show (a) spin, (b) charge, and (c) pair susceptibilities per core site, and (d) the dimensionless midpoint Green function without the LDOS prefactor. Error bars show one jackknife standard error obtained by combining the independent flux and zero-flux ensembles in quadrature. The two cores are correlated regions of the same sample. At \(\alpha=1.62\), the ensembles sample different CDW backgrounds.}
\end{figure}

To test the bulk QSH state without introducing open boundaries, we next ask how electrons inside the periodic \(L=9\) lattice at \(\beta=18\) and \(\lambda_{\mathrm{SOC}}=0.20\) respond to paired \(\pi\) fluxes and whether that response survives once Holstein coupling drives staggered charge order.
Figure~\ref{fig:pi-response} shows the flux-induced contrasts \(\Delta_\pi O=O_\pi-O_0\) at the two six-site cores across \(\alpha=1.52\)--\(1.70\).
On the weak-coupling side for \(\alpha=1.52\)--\(1.60\), the spin, uniform charge, and onsite singlet-pair susceptibilities as well as the midpoint Green function all exhibit clear positive enhancements that agree closely between the two cores.
Across this weak-coupling interval, the uniform charge enhancement exceeds the spin enhancement by roughly two orders of magnitude, while the onsite singlet-pair enhancement is an order of magnitude larger than the spin signal.
Because \(Q_\Omega\) adds the six core sites with equal signs, this strong weak-coupling charge contrast reflects total charge fluctuations inside the flux core and is physically distinct from the staggered sublattice imbalance of CDW order.
As \(\alpha\) approaches the transition window in Figs.~\ref{fig:pi-response}(a)--\ref{fig:pi-response}(d), the spin, pair, and midpoint Green-function contrasts gradually diminish, whereas the uniform charge contrast stays on a high plateau with only a modest decline.

The intermediate coupling \(\alpha=1.62\), immediately adjacent to the finite-size CDW crossing, must be interpreted separately.
At this point, all three susceptibility contrasts turn negative at both cores while the midpoint Green-function contrast drops to a small positive value.
However, the flux ensemble at \(\alpha=1.62\) samples substantially stronger bulk CDW correlations and a different sublattice orientation than the zero-flux reference ensemble, and the two ensembles also differ in the global phases acquired around the periodic torus.
Consequently, the negative contrasts at \(\alpha=1.62\) cannot be attributed to a purely local flux-core response or used to diagnose a topological transition.
In the strong-CDW regime for \(\alpha=1.64\)--\(1.70\), where both ensembles develop strong staggered charge order, all four contrasts collapse to negligible values compared with the weak-coupling enhancements, showing that the flux-induced bulk response fades away once charge order sets in.

\section{Discussion}
\label{sec:discussion}

The upward shift of the CDW crossings can be understood by comparing the two Dirac masses.
For a static staggered potential \(+m\) on \(A\) and \(-m\) on \(B\), one may choose valley labels \(\eta=\pm1\) such that \(m_{\eta\sigma}=m-\eta s_\sigma 3\sqrt{3}\lambda\).
The masses for a given spin have opposite signs when \(|m|<3\sqrt{3}|\lambda|\) and the same sign when \(|m|>3\sqrt{3}|\lambda|\)~\cite{kaneQuantumSpinHall2005,semenoffCondensedmatterSimulationThreedimensional1984a}.
Thus, while a static charge imbalance is compatible with QSH topology over a finite range, the imbalance fluctuates dynamically in the Holstein model and this band criterion does not locate the interacting transition.
Whereas Hubbard repulsion in the Kane--Mele--Hubbard model favors an antiferromagnetic Mott state~\cite{hohenadlerCorrelationEffectsQuantum2011,zhengParticleholeSymmetryInteraction2011,hohenadlerCorrelationEffectsTwodimensional2013}, local phonons drive sublattice charge order and convert the continuous zero-SOC Dirac--CDW transition~\cite{zhangChargeOrderHolstein2019,chenChargedensitywaveTransitionsDirac2019} into a competition between two gapped insulators.
Accordingly, at strong SOC with \(\lambda_{\mathrm{SOC}}=0.20\), the finite-size changes in \(S_0\), \(R_{\mathrm{CDW}}\), and \(v_\alpha\) steepen markedly with system size \(L\), resembling the first-order topological-to-CDW transitions reported in the Haldane--Holstein and correlated two-orbital models~\cite{sousa-juniorRealSpaceTopologyCharge2026a,gaoCompetitionQuantumAnomalous2022}. However, no bimodal charge-order distribution is established here, leaving a sharp continuous evolution open.

The boundary probes reinforce this bulk picture while underscoring finite-size and geometric effects near the transition.
The open-boundary collapse of both \(C_s(i)\) and the edge spectral weight parallels the Haldane--Holstein model~\cite{sousa-juniorRealSpaceTopologyCharge2026a}, while on the cylinder the small single-time spin residuals at \(\alpha=1.62\) accompany a three-order-of-magnitude drop in \(\overline G_e(\pi,\beta/2)\) and therefore do not indicate a surviving gapless helical branch.
At \(\alpha=1.62\) the enhanced interior midpoint weight under OBC is compatible with increased spectral weight within an energy window of order \(T\).
It does not by itself resolve a bulk gap closing or its momentum~\cite{trivediDeviationsFermiliquidBehavior1995}.

The paired-\(\pi\)-flux results complement the cylinder Green functions by probing local fluctuations in a periodic sample.
Viewing an ideal flux-bound Kramers doublet as a local orbital, singly occupied states carry spin whereas empty and doubly occupied states carry local charge~\cite{qiSpinChargeSeparationQuantum2008,ranSpinChargeSeparatedSolitons2008}.
In the repulsive Kane--Mele--Hubbard model, Hubbard repulsion favors single occupancy and produces a predominantly magnetic core response~\cite{assaadTopologicalInvariantQuantum2013}.
Phonon-mediated attraction favors empty and doubly occupied configurations, which gives a physical interpretation of the enhanced charge and pair responses on the weak-coupling side.
The numerical ratios between susceptibilities depend on the operator normalizations in Eq.~\eqref{eq:core_susceptibility}, including the factor \(1/2\) in \(S_\Omega^z\).
In the strong-CDW regime all three susceptibility contrasts are small on the scale of their weak-coupling values.
At the same time, these finite-temperature regional susceptibilities neither resolve a discrete flux-bound zero mode nor establish a phase boundary on their own, and the background mismatch at \(\alpha=1.62\) precludes isolating a purely local defect response at that coupling.

Our study is limited to \(\omega_0=t\), half filling, \(L\le12\) with \(\beta=2L\), and finite-temperature Green-function diagnostics rather than a direct many-body topological invariant~\cite{heTopologicalInvariantsInteracting2016,maiTopologicalPhaseTransition2024a}.
Although the finite-size crossings and the loss of edge weight occur in the same narrow coupling window, the present coupling and size resolution leaves open whether charge order and the loss of QSH topology have distinct thresholds.
At \(\lambda_{\mathrm{SOC}}=0.20\), a test of first-order behavior would be to sample the joint distribution of the magnitude of the staggered density and the interaction energy near the crossing and track phase coexistence with increasing \(L\)~\cite{leeNewNumericalMethod1990}.
Similarly, varying \(\omega_0/t\) at fixed \(g\) would isolate the role of phonon retardation, while extending the finite-size analysis to smaller SOC could determine whether weak first-order behavior emerges at any nonzero \(\lambda_{\mathrm{SOC}}\) or only above a finite tricritical value.

\section{Conclusion}

Using sign-problem-free finite-temperature DQMC with dynamical phonons, we have studied how local Holstein electron-phonon coupling competes with Kane--Mele SOC on the half-filled honeycomb lattice.
Increasing SOC monotonically shifts finite-size CDW crossings to stronger Holstein coupling, and at \(\lambda_{\mathrm{SOC}}=0.20\) the charge structure factor, correlation ratio, and normalized interaction energy \(v_\alpha\) all display sharp, size-steepening changes suggestive of a first-order transition.
Across the same window the bulk Green-function marker decreases, the cylinder loses its low-energy helical edge signature, and the enhanced boundary weight of the open sample disappears.
Complementing these bulk and boundary probes, the paired-\(\pi\)-flux calculations show that, under the operator conventions used here, the weak-coupling core response is strongest in the uniform charge channel and becomes small deep in the CDW regime.
While larger systems and a direct many-body topological diagnostic are needed to resolve the order and relative locations of the thermodynamic transitions, our results identify a concrete coupling range in which phonon-driven staggered charge correlations grow as QSH signatures recede in a time-reversal-invariant setting.

\section*{Acknowledgments}
This work was supported by National Key Laboratory of Computational Physics (No. JK2025-03), NSFC (No. 12474218) and Beijing Natural Science Foundation (No. 1252022).

\section*{Data Availability Statement}
The data that support the findings of this study are available from the corresponding author upon reasonable request, and the CSV datasets underlying the figures will be deposited openly in Zenodo upon publication.


\begin{thebibliography}{46}%
\makeatletter
\providecommand \@ifxundefined [1]{%
 \@ifx{#1\undefined}
}%
\providecommand \@ifnum [1]{%
 \ifnum #1\expandafter \@firstoftwo
 \else \expandafter \@secondoftwo
 \fi
}%
\providecommand \@ifx [1]{%
 \ifx #1\expandafter \@firstoftwo
 \else \expandafter \@secondoftwo
 \fi
}%
\providecommand \natexlab [1]{#1}%
\providecommand \enquote  [1]{``#1''}%
\providecommand \bibnamefont  [1]{#1}%
\providecommand \bibfnamefont [1]{#1}%
\providecommand \citenamefont [1]{#1}%
\providecommand \href@noop [0]{\@secondoftwo}%
\providecommand \href [0]{\begingroup \@sanitize@url \@href}%
\providecommand \@href[1]{\@@startlink{#1}\@@href}%
\providecommand \@@href[1]{\endgroup#1\@@endlink}%
\providecommand \@sanitize@url [0]{\catcode `\\12\catcode `\$12\catcode
  `\&12\catcode `\#12\catcode `\^12\catcode `\_12\catcode `\%12\relax}%
\providecommand \@@startlink[1]{}%
\providecommand \@@endlink[0]{}%
\providecommand \url  [0]{\begingroup\@sanitize@url \@url }%
\providecommand \@url [1]{\endgroup\@href {#1}{\urlprefix }}%
\providecommand \urlprefix  [0]{URL }%
\providecommand \Eprint [0]{\href }%
\providecommand \doibase [0]{https://doi.org/}%
\providecommand \selectlanguage [0]{\@gobble}%
\providecommand \bibinfo  [0]{\@secondoftwo}%
\providecommand \bibfield  [0]{\@secondoftwo}%
\providecommand \translation [1]{[#1]}%
\providecommand \BibitemOpen [0]{}%
\providecommand \bibitemStop [0]{}%
\providecommand \bibitemNoStop [0]{.\EOS\space}%
\providecommand \EOS [0]{\spacefactor3000\relax}%
\providecommand \BibitemShut  [1]{\csname bibitem#1\endcsname}%
\let\auto@bib@innerbib\@empty
\bibitem [{\citenamefont {Hasan}\ and\ \citenamefont
  {Kane}(2010)}]{hasanColloquiumTopologicalInsulators2010}%
  \BibitemOpen
  \bibfield  {author} {\bibinfo {author} {\bibfnamefont {M.~Z.}\ \bibnamefont
  {Hasan}}\ and\ \bibinfo {author} {\bibfnamefont {C.~L.}\ \bibnamefont
  {Kane}},\ }\bibfield  {title} {\bibinfo {title} {Colloquium: Topological
  insulators},\ }\href {https://doi.org/10.1103/RevModPhys.82.3045} {\bibfield
  {journal} {\bibinfo  {journal} {Reviews of Modern Physics}\ }\textbf
  {\bibinfo {volume} {82}},\ \bibinfo {pages} {3045} (\bibinfo {year}
  {2010})}\BibitemShut {NoStop}%
\bibitem [{\citenamefont {Qi}\ and\ \citenamefont
  {Zhang}(2011)}]{qiTopologicalInsulatorsSuperconductors2011}%
  \BibitemOpen
  \bibfield  {author} {\bibinfo {author} {\bibfnamefont {X.-L.}\ \bibnamefont
  {Qi}}\ and\ \bibinfo {author} {\bibfnamefont {S.-C.}\ \bibnamefont {Zhang}},\
  }\bibfield  {title} {\bibinfo {title} {Topological insulators and
  superconductors},\ }\href {https://doi.org/10.1103/RevModPhys.83.1057}
  {\bibfield  {journal} {\bibinfo  {journal} {Reviews of Modern Physics}\
  }\textbf {\bibinfo {volume} {83}},\ \bibinfo {pages} {1057} (\bibinfo {year}
  {2011})}\BibitemShut {NoStop}%
\bibitem [{\citenamefont
  {Rachel}(2018)}]{rachelInteractingTopologicalInsulators2018}%
  \BibitemOpen
  \bibfield  {author} {\bibinfo {author} {\bibfnamefont {S.}~\bibnamefont
  {Rachel}},\ }\bibfield  {title} {\bibinfo {title} {Interacting topological
  insulators: A review},\ }\href {https://doi.org/10.1088/1361-6633/aad6a6}
  {\bibfield  {journal} {\bibinfo  {journal} {Reports on Progress in Physics}\
  }\textbf {\bibinfo {volume} {81}},\ \bibinfo {pages} {116501} (\bibinfo
  {year} {2018})}\BibitemShut {NoStop}%
\bibitem [{\citenamefont {Hohenadler}\ and\ \citenamefont
  {Assaad}(2013)}]{hohenadlerCorrelationEffectsTwodimensional2013}%
  \BibitemOpen
  \bibfield  {author} {\bibinfo {author} {\bibfnamefont {M.}~\bibnamefont
  {Hohenadler}}\ and\ \bibinfo {author} {\bibfnamefont {F.~F.}\ \bibnamefont
  {Assaad}},\ }\bibfield  {title} {\bibinfo {title} {Correlation effects in
  two-dimensional topological insulators},\ }\href
  {https://doi.org/10.1088/0953-8984/25/14/143201} {\bibfield  {journal}
  {\bibinfo  {journal} {Journal of Physics: Condensed Matter}\ }\textbf
  {\bibinfo {volume} {25}},\ \bibinfo {pages} {143201} (\bibinfo {year}
  {2013})}\BibitemShut {NoStop}%
\bibitem [{\citenamefont {Kane}\ and\ \citenamefont
  {Mele}(2005{\natexlab{a}})}]{kaneQuantumSpinHall2005}%
  \BibitemOpen
  \bibfield  {author} {\bibinfo {author} {\bibfnamefont {C.~L.}\ \bibnamefont
  {Kane}}\ and\ \bibinfo {author} {\bibfnamefont {E.~J.}\ \bibnamefont
  {Mele}},\ }\bibfield  {title} {\bibinfo {title} {Quantum spin hall effect in
  graphene},\ }\href {https://doi.org/10.1103/PhysRevLett.95.226801} {\bibfield
   {journal} {\bibinfo  {journal} {Physical Review Letters}\ }\textbf {\bibinfo
  {volume} {95}},\ \bibinfo {pages} {226801} (\bibinfo {year}
  {2005}{\natexlab{a}})}\BibitemShut {NoStop}%
\bibitem [{\citenamefont {Kane}\ and\ \citenamefont
  {Mele}(2005{\natexlab{b}})}]{kane$Z_2$TopologicalOrder2005}%
  \BibitemOpen
  \bibfield  {author} {\bibinfo {author} {\bibfnamefont {C.~L.}\ \bibnamefont
  {Kane}}\ and\ \bibinfo {author} {\bibfnamefont {E.~J.}\ \bibnamefont
  {Mele}},\ }\bibfield  {title} {\bibinfo {title}
  {\$\textbraceleft{{Z}}\textbraceright\_\textbraceleft 2\textbraceright\$
  topological order and the quantum spin hall effect},\ }\href
  {https://doi.org/10.1103/PhysRevLett.95.146802} {\bibfield  {journal}
  {\bibinfo  {journal} {Physical Review Letters}\ }\textbf {\bibinfo {volume}
  {95}},\ \bibinfo {pages} {146802} (\bibinfo {year}
  {2005}{\natexlab{b}})}\BibitemShut {NoStop}%
\bibitem [{\citenamefont
  {Semenoff}(1984)}]{semenoffCondensedmatterSimulationThreedimensional1984a}%
  \BibitemOpen
  \bibfield  {author} {\bibinfo {author} {\bibfnamefont {G.~W.}\ \bibnamefont
  {Semenoff}},\ }\bibfield  {title} {\bibinfo {title} {Condensed-matter
  simulation of a three-dimensional anomaly},\ }\href
  {https://doi.org/10.1103/PhysRevLett.53.2449} {\bibfield  {journal} {\bibinfo
   {journal} {Physical Review Letters}\ }\textbf {\bibinfo {volume} {53}},\
  \bibinfo {pages} {2449} (\bibinfo {year} {1984})}\BibitemShut {NoStop}%
\bibitem [{\citenamefont {Hohenadler}\ \emph {et~al.}(2011)\citenamefont
  {Hohenadler}, \citenamefont {Lang},\ and\ \citenamefont
  {Assaad}}]{hohenadlerCorrelationEffectsQuantum2011}%
  \BibitemOpen
  \bibfield  {author} {\bibinfo {author} {\bibfnamefont {M.}~\bibnamefont
  {Hohenadler}}, \bibinfo {author} {\bibfnamefont {T.~C.}\ \bibnamefont
  {Lang}},\ and\ \bibinfo {author} {\bibfnamefont {F.~F.}\ \bibnamefont
  {Assaad}},\ }\bibfield  {title} {\bibinfo {title} {Correlation effects in
  quantum spin-hall insulators: A quantum monte carlo study},\ }\href
  {https://doi.org/10.1103/PhysRevLett.106.100403} {\bibfield  {journal}
  {\bibinfo  {journal} {Physical Review Letters}\ }\textbf {\bibinfo {volume}
  {106}},\ \bibinfo {pages} {100403} (\bibinfo {year} {2011})}\BibitemShut
  {NoStop}%
\bibitem [{\citenamefont {Zheng}\ \emph {et~al.}(2011)\citenamefont {Zheng},
  \citenamefont {Zhang},\ and\ \citenamefont
  {Wu}}]{zhengParticleholeSymmetryInteraction2011}%
  \BibitemOpen
  \bibfield  {author} {\bibinfo {author} {\bibfnamefont {D.}~\bibnamefont
  {Zheng}}, \bibinfo {author} {\bibfnamefont {G.-M.}\ \bibnamefont {Zhang}},\
  and\ \bibinfo {author} {\bibfnamefont {C.}~\bibnamefont {Wu}},\ }\bibfield
  {title} {\bibinfo {title} {Particle-hole symmetry and interaction effects in
  the kane-mele-hubbard model},\ }\href
  {https://doi.org/10.1103/PhysRevB.84.205121} {\bibfield  {journal} {\bibinfo
  {journal} {Physical Review B}\ }\textbf {\bibinfo {volume} {84}},\ \bibinfo
  {pages} {205121} (\bibinfo {year} {2011})}\BibitemShut {NoStop}%
\bibitem [{\citenamefont
  {Garate}(2013)}]{garatePhononInducedTopologicalTransitions2013}%
  \BibitemOpen
  \bibfield  {author} {\bibinfo {author} {\bibfnamefont {I.}~\bibnamefont
  {Garate}},\ }\bibfield  {title} {\bibinfo {title} {Phonon-induced topological
  transitions and crossovers in {Dirac} materials},\ }\href
  {https://doi.org/10.1103/PhysRevLett.110.046402} {\bibfield  {journal}
  {\bibinfo  {journal} {Physical Review Letters}\ }\textbf {\bibinfo {volume}
  {110}},\ \bibinfo {pages} {046402} (\bibinfo {year} {2013})}\BibitemShut
  {NoStop}%
\bibitem [{\citenamefont {Holstein}(1959)}]{holsteinStudiesPolaronMotion1959}%
  \BibitemOpen
  \bibfield  {author} {\bibinfo {author} {\bibfnamefont {T.}~\bibnamefont
  {Holstein}},\ }\bibfield  {title} {\bibinfo {title} {Studies of polaron
  motion: Part {{I}}. {{The}} molecular-crystal model},\ }\href
  {https://doi.org/10.1016/0003-4916(59)90002-8} {\bibfield  {journal}
  {\bibinfo  {journal} {Annals of Physics}\ }\textbf {\bibinfo {volume} {8}},\
  \bibinfo {pages} {325} (\bibinfo {year} {1959})}\BibitemShut {NoStop}%
\bibitem [{\citenamefont {Zhang}\ \emph {et~al.}(2019)\citenamefont {Zhang},
  \citenamefont {Chiu}, \citenamefont {Costa}, \citenamefont {Batrouni},\ and\
  \citenamefont {Scalettar}}]{zhangChargeOrderHolstein2019}%
  \BibitemOpen
  \bibfield  {author} {\bibinfo {author} {\bibfnamefont {Y.-X.}\ \bibnamefont
  {Zhang}}, \bibinfo {author} {\bibfnamefont {W.-T.}\ \bibnamefont {Chiu}},
  \bibinfo {author} {\bibfnamefont {N.~C.}\ \bibnamefont {Costa}}, \bibinfo
  {author} {\bibfnamefont {G.~G.}\ \bibnamefont {Batrouni}},\ and\ \bibinfo
  {author} {\bibfnamefont {R.~T.}\ \bibnamefont {Scalettar}},\ }\bibfield
  {title} {\bibinfo {title} {Charge order in the holstein model on a honeycomb
  lattice},\ }\href {https://doi.org/10.1103/PhysRevLett.122.077602} {\bibfield
   {journal} {\bibinfo  {journal} {Physical Review Letters}\ }\textbf {\bibinfo
  {volume} {122}},\ \bibinfo {pages} {77602} (\bibinfo {year}
  {2019})}\BibitemShut {NoStop}%
\bibitem [{\citenamefont {Chen}\ \emph {et~al.}(2019)\citenamefont {Chen},
  \citenamefont {Xu}, \citenamefont {Meng},\ and\ \citenamefont
  {Hohenadler}}]{chenChargedensitywaveTransitionsDirac2019}%
  \BibitemOpen
  \bibfield  {author} {\bibinfo {author} {\bibfnamefont {C.}~\bibnamefont
  {Chen}}, \bibinfo {author} {\bibfnamefont {X.~Y.}\ \bibnamefont {Xu}},
  \bibinfo {author} {\bibfnamefont {Z.~Y.}\ \bibnamefont {Meng}},\ and\
  \bibinfo {author} {\bibfnamefont {M.}~\bibnamefont {Hohenadler}},\ }\bibfield
   {title} {\bibinfo {title} {Charge-density-wave transitions of dirac fermions
  coupled to phonons},\ }\href {https://doi.org/10.1103/PhysRevLett.122.077601}
  {\bibfield  {journal} {\bibinfo  {journal} {Physical Review Letters}\
  }\textbf {\bibinfo {volume} {122}},\ \bibinfo {pages} {077601} (\bibinfo
  {year} {2019})}\BibitemShut {NoStop}%
\bibitem [{\citenamefont {Ying}\ \emph {et~al.}(2024)\citenamefont {Ying},
  \citenamefont {Xu},\ and\ \citenamefont {Guo}}]{yingChargeDensityWave2024}%
  \BibitemOpen
  \bibfield  {author} {\bibinfo {author} {\bibfnamefont {T.}~\bibnamefont
  {Ying}}, \bibinfo {author} {\bibfnamefont {Y.}~\bibnamefont {Xu}},\ and\
  \bibinfo {author} {\bibfnamefont {H.}~\bibnamefont {Guo}},\ }\bibfield
  {title} {\bibinfo {title} {Charge density wave and pairing order in the
  {{Holstein}} model on the honeycomb lattice away from half-filling},\ }\href
  {https://doi.org/10.1103/PhysRevB.110.205145} {\bibfield  {journal} {\bibinfo
   {journal} {Physical Review B}\ }\textbf {\bibinfo {volume} {110}},\ \bibinfo
  {pages} {205145} (\bibinfo {year} {2024})}\BibitemShut {NoStop}%
\bibitem [{\citenamefont {Costa}\ \emph {et~al.}(2021)\citenamefont {Costa},
  \citenamefont {Seki},\ and\ \citenamefont
  {Sorella}}]{costaMagnetismChargeOrder2021}%
  \BibitemOpen
  \bibfield  {author} {\bibinfo {author} {\bibfnamefont {N.~C.}\ \bibnamefont
  {Costa}}, \bibinfo {author} {\bibfnamefont {K.}~\bibnamefont {Seki}},\ and\
  \bibinfo {author} {\bibfnamefont {S.}~\bibnamefont {Sorella}},\ }\bibfield
  {title} {\bibinfo {title} {Magnetism and {{Charge Order}} in the {{Honeycomb
  Lattice}}},\ }\href {https://doi.org/10.1103/PhysRevLett.126.107205}
  {\bibfield  {journal} {\bibinfo  {journal} {Physical Review Letters}\
  }\textbf {\bibinfo {volume} {126}},\ \bibinfo {pages} {107205} (\bibinfo
  {year} {2021})}\BibitemShut {NoStop}%
\bibitem [{\citenamefont {Johnston}\ \emph {et~al.}(2013)\citenamefont
  {Johnston}, \citenamefont {Nowadnick}, \citenamefont {Kung}, \citenamefont
  {Moritz}, \citenamefont {Scalettar},\ and\ \citenamefont
  {Devereaux}}]{johnstonDeterminantQuantumMonte2013}%
  \BibitemOpen
  \bibfield  {author} {\bibinfo {author} {\bibfnamefont {S.}~\bibnamefont
  {Johnston}}, \bibinfo {author} {\bibfnamefont {E.~A.}\ \bibnamefont
  {Nowadnick}}, \bibinfo {author} {\bibfnamefont {Y.~F.}\ \bibnamefont {Kung}},
  \bibinfo {author} {\bibfnamefont {B.}~\bibnamefont {Moritz}}, \bibinfo
  {author} {\bibfnamefont {R.~T.}\ \bibnamefont {Scalettar}},\ and\ \bibinfo
  {author} {\bibfnamefont {T.~P.}\ \bibnamefont {Devereaux}},\ }\bibfield
  {title} {\bibinfo {title} {Determinant quantum {{Monte Carlo}} study of the
  two-dimensional single-band {{Hubbard-Holstein}} model},\ }\href
  {https://doi.org/10.1103/PhysRevB.87.235133} {\bibfield  {journal} {\bibinfo
  {journal} {Physical Review B}\ }\textbf {\bibinfo {volume} {87}},\ \bibinfo
  {pages} {235133} (\bibinfo {year} {2013})}\BibitemShut {NoStop}%
\bibitem [{\citenamefont {Bradley}\ \emph {et~al.}(2023)\citenamefont
  {Bradley}, \citenamefont {{Cohen-Stead}}, \citenamefont {Johnston},
  \citenamefont {Barros},\ and\ \citenamefont
  {Scalettar}}]{bradleyChargeOrderKagome2023}%
  \BibitemOpen
  \bibfield  {author} {\bibinfo {author} {\bibfnamefont {O.}~\bibnamefont
  {Bradley}}, \bibinfo {author} {\bibfnamefont {B.}~\bibnamefont
  {{Cohen-Stead}}}, \bibinfo {author} {\bibfnamefont {S.}~\bibnamefont
  {Johnston}}, \bibinfo {author} {\bibfnamefont {K.}~\bibnamefont {Barros}},\
  and\ \bibinfo {author} {\bibfnamefont {R.~T.}\ \bibnamefont {Scalettar}},\
  }\bibfield  {title} {\bibinfo {title} {Charge order in the kagome lattice
  holstein model: A hybrid monte carlo study},\ }\href
  {https://doi.org/10.1038/s41535-023-00553-y} {\bibfield  {journal} {\bibinfo
  {journal} {npj Quantum Materials}\ }\textbf {\bibinfo {volume} {8}},\
  \bibinfo {pages} {21} (\bibinfo {year} {2023})}\BibitemShut {NoStop}%
\bibitem [{\citenamefont {Jiang}\ \emph {et~al.}(2021)\citenamefont {Jiang},
  \citenamefont {Yin}, \citenamefont {Denner}, \citenamefont {Shumiya},
  \citenamefont {Ortiz}, \citenamefont {Xu}, \citenamefont {Guguchia},
  \citenamefont {He}, \citenamefont {Hossain}, \citenamefont {Liu},
  \citenamefont {Ruff}, \citenamefont {Kautzsch}, \citenamefont {Zhang},
  \citenamefont {Chang}, \citenamefont {Belopolski}, \citenamefont {Zhang},
  \citenamefont {Cochran}, \citenamefont {Multer}, \citenamefont {Litskevich},
  \citenamefont {Cheng}, \citenamefont {Yang}, \citenamefont {Wang},
  \citenamefont {Thomale}, \citenamefont {Neupert}, \citenamefont {Wilson},\
  and\ \citenamefont {Hasan}}]{jiangUnconventionalChiralCharge2021}%
  \BibitemOpen
  \bibfield  {author} {\bibinfo {author} {\bibfnamefont {Y.-X.}\ \bibnamefont
  {Jiang}}, \bibinfo {author} {\bibfnamefont {J.-X.}\ \bibnamefont {Yin}},
  \bibinfo {author} {\bibfnamefont {M.~M.}\ \bibnamefont {Denner}}, \bibinfo
  {author} {\bibfnamefont {N.}~\bibnamefont {Shumiya}}, \bibinfo {author}
  {\bibfnamefont {B.~R.}\ \bibnamefont {Ortiz}}, \bibinfo {author}
  {\bibfnamefont {G.}~\bibnamefont {Xu}}, \bibinfo {author} {\bibfnamefont
  {Z.}~\bibnamefont {Guguchia}}, \bibinfo {author} {\bibfnamefont
  {J.}~\bibnamefont {He}}, \bibinfo {author} {\bibfnamefont {M.~S.}\
  \bibnamefont {Hossain}}, \bibinfo {author} {\bibfnamefont {X.}~\bibnamefont
  {Liu}}, \bibinfo {author} {\bibfnamefont {J.}~\bibnamefont {Ruff}}, \bibinfo
  {author} {\bibfnamefont {L.}~\bibnamefont {Kautzsch}}, \bibinfo {author}
  {\bibfnamefont {S.~S.}\ \bibnamefont {Zhang}}, \bibinfo {author}
  {\bibfnamefont {G.}~\bibnamefont {Chang}}, \bibinfo {author} {\bibfnamefont
  {I.}~\bibnamefont {Belopolski}}, \bibinfo {author} {\bibfnamefont
  {Q.}~\bibnamefont {Zhang}}, \bibinfo {author} {\bibfnamefont {T.~A.}\
  \bibnamefont {Cochran}}, \bibinfo {author} {\bibfnamefont {D.}~\bibnamefont
  {Multer}}, \bibinfo {author} {\bibfnamefont {M.}~\bibnamefont {Litskevich}},
  \bibinfo {author} {\bibfnamefont {Z.-J.}\ \bibnamefont {Cheng}}, \bibinfo
  {author} {\bibfnamefont {X.~P.}\ \bibnamefont {Yang}}, \bibinfo {author}
  {\bibfnamefont {Z.}~\bibnamefont {Wang}}, \bibinfo {author} {\bibfnamefont
  {R.}~\bibnamefont {Thomale}}, \bibinfo {author} {\bibfnamefont
  {T.}~\bibnamefont {Neupert}}, \bibinfo {author} {\bibfnamefont {S.~D.}\
  \bibnamefont {Wilson}},\ and\ \bibinfo {author} {\bibfnamefont {M.~Z.}\
  \bibnamefont {Hasan}},\ }\bibfield  {title} {\bibinfo {title} {Unconventional
  chiral charge order in kagome superconductor {{KV3Sb5}}},\ }\href
  {https://doi.org/10.1038/s41563-021-01034-y} {\bibfield  {journal} {\bibinfo
  {journal} {Nature Materials}\ }\textbf {\bibinfo {volume} {20}},\ \bibinfo
  {pages} {1353} (\bibinfo {year} {2021})}\BibitemShut {NoStop}%
\bibitem [{\citenamefont {Shi}\ \emph {et~al.}(2021)\citenamefont {Shi},
  \citenamefont {Wieder}, \citenamefont {Meyerheim}, \citenamefont {Sun},
  \citenamefont {Zhang}, \citenamefont {Li}, \citenamefont {Shen},
  \citenamefont {Qi}, \citenamefont {Yang}, \citenamefont {Jena}, \citenamefont
  {Werner}, \citenamefont {Koepernik}, \citenamefont {Parkin}, \citenamefont
  {Chen}, \citenamefont {Felser}, \citenamefont {Bernevig},\ and\ \citenamefont
  {Wang}}]{shiChargedensitywaveTopologicalSemimetal2021}%
  \BibitemOpen
  \bibfield  {author} {\bibinfo {author} {\bibfnamefont {W.}~\bibnamefont
  {Shi}}, \bibinfo {author} {\bibfnamefont {B.~J.}\ \bibnamefont {Wieder}},
  \bibinfo {author} {\bibfnamefont {H.~L.}\ \bibnamefont {Meyerheim}}, \bibinfo
  {author} {\bibfnamefont {Y.}~\bibnamefont {Sun}}, \bibinfo {author}
  {\bibfnamefont {Y.}~\bibnamefont {Zhang}}, \bibinfo {author} {\bibfnamefont
  {Y.}~\bibnamefont {Li}}, \bibinfo {author} {\bibfnamefont {L.}~\bibnamefont
  {Shen}}, \bibinfo {author} {\bibfnamefont {Y.}~\bibnamefont {Qi}}, \bibinfo
  {author} {\bibfnamefont {L.}~\bibnamefont {Yang}}, \bibinfo {author}
  {\bibfnamefont {J.}~\bibnamefont {Jena}}, \bibinfo {author} {\bibfnamefont
  {P.}~\bibnamefont {Werner}}, \bibinfo {author} {\bibfnamefont
  {K.}~\bibnamefont {Koepernik}}, \bibinfo {author} {\bibfnamefont
  {S.}~\bibnamefont {Parkin}}, \bibinfo {author} {\bibfnamefont
  {Y.}~\bibnamefont {Chen}}, \bibinfo {author} {\bibfnamefont {C.}~\bibnamefont
  {Felser}}, \bibinfo {author} {\bibfnamefont {B.~A.}\ \bibnamefont
  {Bernevig}},\ and\ \bibinfo {author} {\bibfnamefont {Z.}~\bibnamefont
  {Wang}},\ }\bibfield  {title} {\bibinfo {title} {A charge-density-wave
  topological semimetal},\ }\href {https://doi.org/10.1038/s41567-020-01104-z}
  {\bibfield  {journal} {\bibinfo  {journal} {Nature Physics}\ }\textbf
  {\bibinfo {volume} {17}},\ \bibinfo {pages} {381} (\bibinfo {year}
  {2021})}\BibitemShut {NoStop}%
\bibitem [{\citenamefont {Islam}\ \emph {et~al.}(2024)\citenamefont {Islam},
  \citenamefont {Bhattacharyya},\ and\ \citenamefont
  {Basu}}]{islamElectronphononCouplingInduced2024}%
  \BibitemOpen
  \bibfield  {author} {\bibinfo {author} {\bibfnamefont {M.}~\bibnamefont
  {Islam}}, \bibinfo {author} {\bibfnamefont {K.}~\bibnamefont
  {Bhattacharyya}},\ and\ \bibinfo {author} {\bibfnamefont {S.}~\bibnamefont
  {Basu}},\ }\bibfield  {title} {\bibinfo {title} {Electron-phonon coupling
  induced topological phase transition in an \$\textbackslash
  ensuremath\textbraceleft\textbackslash alpha\textbraceright\textbackslash
  text\textbraceleft\textbackslash ensuremath\textbraceleft
  -\textbraceright\textbraceright\textbraceleft{{T}}\textbraceright\_\textbraceleft
  3\textbraceright\$ haldane-holstein model},\ }\href
  {https://doi.org/10.1103/PhysRevB.110.045426} {\bibfield  {journal} {\bibinfo
   {journal} {Physical Review B}\ }\textbf {\bibinfo {volume} {110}},\ \bibinfo
  {pages} {45426} (\bibinfo {year} {2024})}\BibitemShut {NoStop}%
\bibitem [{\citenamefont {Bhattacharyya}\ \emph {et~al.}(2024)\citenamefont
  {Bhattacharyya}, \citenamefont {Lahiri}, \citenamefont {Islam},\ and\
  \citenamefont {Basu}}]{bhattacharyyaHolsteinPolaronPseudospin12024a}%
  \BibitemOpen
  \bibfield  {author} {\bibinfo {author} {\bibfnamefont {K.}~\bibnamefont
  {Bhattacharyya}}, \bibinfo {author} {\bibfnamefont {S.}~\bibnamefont
  {Lahiri}}, \bibinfo {author} {\bibfnamefont {M.}~\bibnamefont {Islam}},\ and\
  \bibinfo {author} {\bibfnamefont {S.}~\bibnamefont {Basu}},\ }\bibfield
  {title} {\bibinfo {title} {Holstein polaron in a pseudospin-1 quantum spin
  {{Hall}} system: {{First}}- and second-order topological phase transitions},\
  }\href {https://doi.org/10.1103/PhysRevB.110.235432} {\bibfield  {journal}
  {\bibinfo  {journal} {Physical Review B}\ }\textbf {\bibinfo {volume}
  {110}},\ \bibinfo {pages} {235432} (\bibinfo {year} {2024})}\BibitemShut
  {NoStop}%
\bibitem [{\citenamefont {Cangemi}\ \emph
  {et~al.}(2019{\natexlab{a}})\citenamefont {Cangemi}, \citenamefont
  {Mishchenko}, \citenamefont {Nagaosa}, \citenamefont {Cataudella},\ and\
  \citenamefont {De~Filippis}}]{cangemiTopologicalQuantumTransition2019}%
  \BibitemOpen
  \bibfield  {author} {\bibinfo {author} {\bibfnamefont {L.~M.}\ \bibnamefont
  {Cangemi}}, \bibinfo {author} {\bibfnamefont {A.~S.}\ \bibnamefont
  {Mishchenko}}, \bibinfo {author} {\bibfnamefont {N.}~\bibnamefont {Nagaosa}},
  \bibinfo {author} {\bibfnamefont {V.}~\bibnamefont {Cataudella}},\ and\
  \bibinfo {author} {\bibfnamefont {G.}~\bibnamefont {De~Filippis}},\
  }\bibfield  {title} {\bibinfo {title} {Topological quantum transition driven
  by charge-phonon coupling in the {Haldane} {Chern} insulator},\ }\href
  {https://doi.org/10.1103/PhysRevLett.123.046401} {\bibfield  {journal}
  {\bibinfo  {journal} {Physical Review Letters}\ }\textbf {\bibinfo {volume}
  {123}},\ \bibinfo {pages} {046401} (\bibinfo {year}
  {2019}{\natexlab{a}})}\BibitemShut {NoStop}%
\bibitem [{\citenamefont {{Sousa-J{\'u}nior}}\ \emph
  {et~al.}(2026)\citenamefont {{Sousa-J{\'u}nior}}, \citenamefont
  {Fa{\'u}ndez}, \citenamefont {Cysne}, \citenamefont {Scalettar},\ and\
  \citenamefont {Mondaini}}]{sousa-juniorRealSpaceTopologyCharge2026a}%
  \BibitemOpen
  \bibfield  {author} {\bibinfo {author} {\bibfnamefont {S.~D.~A.}\
  \bibnamefont {{Sousa-J{\'u}nior}}}, \bibinfo {author} {\bibfnamefont
  {J.}~\bibnamefont {Fa{\'u}ndez}}, \bibinfo {author} {\bibfnamefont {T.~P.}\
  \bibnamefont {Cysne}}, \bibinfo {author} {\bibfnamefont {R.~T.}\ \bibnamefont
  {Scalettar}},\ and\ \bibinfo {author} {\bibfnamefont {R.}~\bibnamefont
  {Mondaini}},\ }\bibfield  {title} {\bibinfo {title} {Real-space topology and
  charge order in the haldane-holstein model},\ }\href
  {https://doi.org/10.1103/s1my-sryj} {\bibfield  {journal} {\bibinfo
  {journal} {Physical Review Letters}\ }\textbf {\bibinfo {volume} {136}},\
  \bibinfo {pages} {256501} (\bibinfo {year} {2026})}\BibitemShut {NoStop}%
\bibitem [{\citenamefont {Cangemi}\ \emph
  {et~al.}(2019{\natexlab{b}})\citenamefont {Cangemi}, \citenamefont
  {Mishchenko}, \citenamefont {Nagaosa}, \citenamefont {Cataudella},\ and\
  \citenamefont {De~Filippis}}]{cangemiTopologicalPhaseTransition2019}%
  \BibitemOpen
  \bibfield  {author} {\bibinfo {author} {\bibfnamefont {L.~M.}\ \bibnamefont
  {Cangemi}}, \bibinfo {author} {\bibfnamefont {A.~S.}\ \bibnamefont
  {Mishchenko}}, \bibinfo {author} {\bibfnamefont {N.}~\bibnamefont {Nagaosa}},
  \bibinfo {author} {\bibfnamefont {V.}~\bibnamefont {Cataudella}},\ and\
  \bibinfo {author} {\bibfnamefont {G.}~\bibnamefont {De~Filippis}},\ }\href
  {https://doi.org/10.48550/arXiv.1905.01383} {\bibinfo {title} {Topological
  phase transition in quantum spin {{Hall}} insulator in the presence of charge
  lattice coupling}} (\bibinfo {year} {2019}{\natexlab{b}}),\ \Eprint
  {https://arxiv.org/abs/1905.01383} {arXiv:1905.01383 [cond-mat.str-el]}
  \BibitemShut {NoStop}%
\bibitem [{\citenamefont {Sankar}\ \emph {et~al.}(2025)\citenamefont {Sankar},
  \citenamefont {Mukhopadhyay}, \citenamefont {Yadam}, \citenamefont
  {Kulkarni},\ and\ \citenamefont
  {Krishna}}]{sankarInterplayElectronphononInteraction2025}%
  \BibitemOpen
  \bibfield  {author} {\bibinfo {author} {\bibfnamefont {I.}~\bibnamefont
  {Sankar}}, \bibinfo {author} {\bibfnamefont {S.}~\bibnamefont
  {Mukhopadhyay}}, \bibinfo {author} {\bibfnamefont {S.}~\bibnamefont {Yadam}},
  \bibinfo {author} {\bibfnamefont {R.}~\bibnamefont {Kulkarni}},\ and\
  \bibinfo {author} {\bibfnamefont {C.~H.}\ \bibnamefont {Krishna}},\
  }\bibfield  {title} {\bibinfo {title} {Interplay of electron-phonon
  interaction and {{Rashba}} spin-orbit coupling in the {{Kane-Mele}} model},\
  }\href {https://doi.org/10.1016/j.physb.2025.417503} {\bibfield  {journal}
  {\bibinfo  {journal} {Physica B: Condensed Matter}\ }\textbf {\bibinfo
  {volume} {714}},\ \bibinfo {pages} {417503} (\bibinfo {year}
  {2025})}\BibitemShut {NoStop}%
\bibitem [{\citenamefont {Fa{\'u}ndez}\ \emph {et~al.}(2026)\citenamefont
  {Fa{\'u}ndez}, \citenamefont {Fontenele}, \citenamefont {{Sousa-J{\'u}nior}},
  \citenamefont {Assaad},\ and\ \citenamefont
  {Costa}}]{faundezTwodimensionalRashbaHolsteinModel2026}%
  \BibitemOpen
  \bibfield  {author} {\bibinfo {author} {\bibfnamefont {J.}~\bibnamefont
  {Fa{\'u}ndez}}, \bibinfo {author} {\bibfnamefont {R.~A.}\ \bibnamefont
  {Fontenele}}, \bibinfo {author} {\bibfnamefont {S.~d.~A.}\ \bibnamefont
  {{Sousa-J{\'u}nior}}}, \bibinfo {author} {\bibfnamefont {F.~F.}\ \bibnamefont
  {Assaad}},\ and\ \bibinfo {author} {\bibfnamefont {N.~C.}\ \bibnamefont
  {Costa}},\ }\bibfield  {title} {\bibinfo {title} {Two-dimensional
  rashba-holstein model: Quantum monte carlo approach},\ }\href
  {https://doi.org/10.1103/rvpc-jw1n} {\bibfield  {journal} {\bibinfo
  {journal} {Physical Review B}\ }\textbf {\bibinfo {volume} {113}},\ \bibinfo
  {pages} {155109} (\bibinfo {year} {2026})}\BibitemShut {NoStop}%
\bibitem [{\citenamefont {Qi}\ and\ \citenamefont
  {Zhang}(2008)}]{qiSpinChargeSeparationQuantum2008}%
  \BibitemOpen
  \bibfield  {author} {\bibinfo {author} {\bibfnamefont {X.-L.}\ \bibnamefont
  {Qi}}\ and\ \bibinfo {author} {\bibfnamefont {S.-C.}\ \bibnamefont {Zhang}},\
  }\bibfield  {title} {\bibinfo {title} {Spin-charge separation in the quantum
  spin hall state},\ }\href {https://doi.org/10.1103/PhysRevLett.101.086802}
  {\bibfield  {journal} {\bibinfo  {journal} {Physical Review Letters}\
  }\textbf {\bibinfo {volume} {101}},\ \bibinfo {pages} {086802} (\bibinfo
  {year} {2008})}\BibitemShut {NoStop}%
\bibitem [{\citenamefont {Ran}\ \emph {et~al.}(2008)\citenamefont {Ran},
  \citenamefont {Vishwanath},\ and\ \citenamefont
  {Lee}}]{ranSpinChargeSeparatedSolitons2008}%
  \BibitemOpen
  \bibfield  {author} {\bibinfo {author} {\bibfnamefont {Y.}~\bibnamefont
  {Ran}}, \bibinfo {author} {\bibfnamefont {A.}~\bibnamefont {Vishwanath}},\
  and\ \bibinfo {author} {\bibfnamefont {D.-H.}\ \bibnamefont {Lee}},\
  }\bibfield  {title} {\bibinfo {title} {Spin-charge separated solitons in a
  topological band insulator},\ }\href
  {https://doi.org/10.1103/PhysRevLett.101.086801} {\bibfield  {journal}
  {\bibinfo  {journal} {Physical Review Letters}\ }\textbf {\bibinfo {volume}
  {101}},\ \bibinfo {pages} {086801} (\bibinfo {year} {2008})}\BibitemShut
  {NoStop}%
\bibitem [{\citenamefont {Assaad}\ \emph {et~al.}(2022)\citenamefont {Assaad},
  \citenamefont {Bercx}, \citenamefont {Goth}, \citenamefont {G{\"o}tz},
  \citenamefont {Hofmann}, \citenamefont {Huffman}, \citenamefont {Liu},
  \citenamefont {Parisen~Toldin}, \citenamefont {Portela},\ and\ \citenamefont
  {Schwab}}]{assaadALFAlgorithmsLattice2022}%
  \BibitemOpen
  \bibfield  {author} {\bibinfo {author} {\bibfnamefont {F.~F.}\ \bibnamefont
  {Assaad}}, \bibinfo {author} {\bibfnamefont {M.}~\bibnamefont {Bercx}},
  \bibinfo {author} {\bibfnamefont {F.}~\bibnamefont {Goth}}, \bibinfo {author}
  {\bibfnamefont {A.}~\bibnamefont {G{\"o}tz}}, \bibinfo {author}
  {\bibfnamefont {J.~S.}\ \bibnamefont {Hofmann}}, \bibinfo {author}
  {\bibfnamefont {E.}~\bibnamefont {Huffman}}, \bibinfo {author} {\bibfnamefont
  {Z.}~\bibnamefont {Liu}}, \bibinfo {author} {\bibfnamefont {F.}~\bibnamefont
  {Parisen~Toldin}}, \bibinfo {author} {\bibfnamefont {J.~S.~E.}\ \bibnamefont
  {Portela}},\ and\ \bibinfo {author} {\bibfnamefont {J.}~\bibnamefont
  {Schwab}},\ }\bibfield  {title} {\bibinfo {title} {The {{ALF}} (algorithms
  for lattice fermions) project release 2.0: Documentation for the
  auxiliary-field quantum monte carlo code},\ }\href
  {https://doi.org/10.21468/SciPostPhysCodeb.1} {\bibfield  {journal} {\bibinfo
   {journal} {SciPost Physics Codebases}\ ,\ \bibinfo {pages} {1}} (\bibinfo
  {year} {2022})}\BibitemShut {NoStop}%
\bibitem [{\citenamefont {Blankenbecler}\ \emph {et~al.}(1981)\citenamefont
  {Blankenbecler}, \citenamefont {Scalapino},\ and\ \citenamefont
  {Sugar}}]{blankenbeclerMonteCarloCalculations1981a}%
  \BibitemOpen
  \bibfield  {author} {\bibinfo {author} {\bibfnamefont {R.}~\bibnamefont
  {Blankenbecler}}, \bibinfo {author} {\bibfnamefont {D.~J.}\ \bibnamefont
  {Scalapino}},\ and\ \bibinfo {author} {\bibfnamefont {R.~L.}\ \bibnamefont
  {Sugar}},\ }\bibfield  {title} {\bibinfo {title} {Monte carlo calculations of
  coupled boson-fermion systems. {{I}}},\ }\href
  {https://doi.org/10.1103/PhysRevD.24.2278} {\bibfield  {journal} {\bibinfo
  {journal} {Physical Review D}\ }\textbf {\bibinfo {volume} {24}},\ \bibinfo
  {pages} {2278} (\bibinfo {year} {1981})}\BibitemShut {NoStop}%
\bibitem [{\citenamefont {Duane}\ \emph {et~al.}(1987)\citenamefont {Duane},
  \citenamefont {Kennedy}, \citenamefont {Pendleton},\ and\ \citenamefont
  {Roweth}}]{duaneHybridMonteCarlo1987}%
  \BibitemOpen
  \bibfield  {author} {\bibinfo {author} {\bibfnamefont {S.}~\bibnamefont
  {Duane}}, \bibinfo {author} {\bibfnamefont {A.~D.}\ \bibnamefont {Kennedy}},
  \bibinfo {author} {\bibfnamefont {B.~J.}\ \bibnamefont {Pendleton}},\ and\
  \bibinfo {author} {\bibfnamefont {D.}~\bibnamefont {Roweth}},\ }\bibfield
  {title} {\bibinfo {title} {Hybrid monte carlo},\ }\href
  {https://doi.org/10.1016/0370-2693(87)91197-X} {\bibfield  {journal}
  {\bibinfo  {journal} {Physics Letters B}\ }\textbf {\bibinfo {volume}
  {195}},\ \bibinfo {pages} {216} (\bibinfo {year} {1987})}\BibitemShut
  {NoStop}%
\bibitem [{\citenamefont {{Cohen-Stead}}\ \emph {et~al.}(2022)\citenamefont
  {{Cohen-Stead}}, \citenamefont {Bradley}, \citenamefont {Miles},
  \citenamefont {Batrouni}, \citenamefont {Scalettar},\ and\ \citenamefont
  {Barros}}]{cohen-steadFastScalableQuantum2022}%
  \BibitemOpen
  \bibfield  {author} {\bibinfo {author} {\bibfnamefont {B.}~\bibnamefont
  {{Cohen-Stead}}}, \bibinfo {author} {\bibfnamefont {O.}~\bibnamefont
  {Bradley}}, \bibinfo {author} {\bibfnamefont {C.}~\bibnamefont {Miles}},
  \bibinfo {author} {\bibfnamefont {G.}~\bibnamefont {Batrouni}}, \bibinfo
  {author} {\bibfnamefont {R.}~\bibnamefont {Scalettar}},\ and\ \bibinfo
  {author} {\bibfnamefont {K.}~\bibnamefont {Barros}},\ }\bibfield  {title}
  {\bibinfo {title} {Fast and scalable quantum {{Monte Carlo}} simulations of
  electron-phonon models},\ }\href
  {https://doi.org/10.1103/PhysRevE.105.065302} {\bibfield  {journal} {\bibinfo
   {journal} {Physical Review E}\ }\textbf {\bibinfo {volume} {105}},\ \bibinfo
  {pages} {065302} (\bibinfo {year} {2022})}\BibitemShut {NoStop}%
\bibitem [{\citenamefont {Lu}\ \emph {et~al.}(2022)\citenamefont {Lu},
  \citenamefont {Li}, \citenamefont {Chen}, \citenamefont {Li}, \citenamefont
  {Qi},\ and\ \citenamefont {Meng}}]{luNetworkInitializedMonteCarlo2022}%
  \BibitemOpen
  \bibfield  {author} {\bibinfo {author} {\bibfnamefont {H.}~\bibnamefont
  {Lu}}, \bibinfo {author} {\bibfnamefont {C.}~\bibnamefont {Li}}, \bibinfo
  {author} {\bibfnamefont {B.-B.}\ \bibnamefont {Chen}}, \bibinfo {author}
  {\bibfnamefont {W.}~\bibnamefont {Li}}, \bibinfo {author} {\bibfnamefont
  {Y.}~\bibnamefont {Qi}},\ and\ \bibinfo {author} {\bibfnamefont {Z.~Y.}\
  \bibnamefont {Meng}},\ }\bibfield  {title} {\bibinfo {title}
  {Network-initialized monte carlo based on generative neural networks},\
  }\href {https://doi.org/10.1088/0256-307X/39/5/050701} {\bibfield  {journal}
  {\bibinfo  {journal} {Chinese Physics Letters}\ }\textbf {\bibinfo {volume}
  {39}},\ \bibinfo {pages} {050701} (\bibinfo {year} {2022})}\BibitemShut
  {NoStop}%
\bibitem [{\citenamefont {Pons}\ \emph {et~al.}(2020)\citenamefont {Pons},
  \citenamefont {Juli{\'a}-D{\'i}az}, \citenamefont {Polls}, \citenamefont
  {Rios},\ and\ \citenamefont
  {Vida{\~n}a}}]{ponsHellmannFeynmanFiniteTemperature2020}%
  \BibitemOpen
  \bibfield  {author} {\bibinfo {author} {\bibfnamefont {M.}~\bibnamefont
  {Pons}}, \bibinfo {author} {\bibfnamefont {B.}~\bibnamefont
  {Juli{\'a}-D{\'i}az}}, \bibinfo {author} {\bibfnamefont {A.}~\bibnamefont
  {Polls}}, \bibinfo {author} {\bibfnamefont {A.}~\bibnamefont {Rios}},\ and\
  \bibinfo {author} {\bibfnamefont {I.}~\bibnamefont {Vida{\~n}a}},\ }\bibfield
   {title} {\bibinfo {title} {The {Hellmann--Feynman} theorem at finite
  temperature},\ }\href {https://doi.org/10.1119/10.0001233} {\bibfield
  {journal} {\bibinfo  {journal} {American Journal of Physics}\ }\textbf
  {\bibinfo {volume} {88}},\ \bibinfo {pages} {503} (\bibinfo {year}
  {2020})}\BibitemShut {NoStop}%
\bibitem [{\citenamefont {Bianco}\ and\ \citenamefont
  {Resta}(2011)}]{biancoMappingTopologicalOrder2011}%
  \BibitemOpen
  \bibfield  {author} {\bibinfo {author} {\bibfnamefont {R.}~\bibnamefont
  {Bianco}}\ and\ \bibinfo {author} {\bibfnamefont {R.}~\bibnamefont {Resta}},\
  }\bibfield  {title} {\bibinfo {title} {Mapping topological order in
  coordinate space},\ }\href {https://doi.org/10.1103/PhysRevB.84.241106}
  {\bibfield  {journal} {\bibinfo  {journal} {Physical Review B}\ }\textbf
  {\bibinfo {volume} {84}},\ \bibinfo {pages} {241106} (\bibinfo {year}
  {2011})}\BibitemShut {NoStop}%
\bibitem [{\citenamefont {Sheng}\ \emph {et~al.}(2006)\citenamefont {Sheng},
  \citenamefont {Weng}, \citenamefont {Sheng},\ and\ \citenamefont
  {Haldane}}]{shengQuantumSpinhallEffect2006}%
  \BibitemOpen
  \bibfield  {author} {\bibinfo {author} {\bibfnamefont {D.~N.}\ \bibnamefont
  {Sheng}}, \bibinfo {author} {\bibfnamefont {Z.~Y.}\ \bibnamefont {Weng}},
  \bibinfo {author} {\bibfnamefont {L.}~\bibnamefont {Sheng}},\ and\ \bibinfo
  {author} {\bibfnamefont {F.~D.~M.}\ \bibnamefont {Haldane}},\ }\bibfield
  {title} {\bibinfo {title} {Quantum spin-hall effect and topologically
  invariant chern numbers},\ }\href
  {https://doi.org/10.1103/PhysRevLett.97.036808} {\bibfield  {journal}
  {\bibinfo  {journal} {Physical Review Letters}\ }\textbf {\bibinfo {volume}
  {97}},\ \bibinfo {pages} {036808} (\bibinfo {year} {2006})}\BibitemShut
  {NoStop}%
\bibitem [{\citenamefont {Prodan}(2009)}]{prodanRobustnessSpinchernNumber2009}%
  \BibitemOpen
  \bibfield  {author} {\bibinfo {author} {\bibfnamefont {E.}~\bibnamefont
  {Prodan}},\ }\bibfield  {title} {\bibinfo {title} {Robustness of the
  spin-chern number},\ }\href {https://doi.org/10.1103/PhysRevB.80.125327}
  {\bibfield  {journal} {\bibinfo  {journal} {Physical Review B}\ }\textbf
  {\bibinfo {volume} {80}},\ \bibinfo {pages} {125327} (\bibinfo {year}
  {2009})}\BibitemShut {NoStop}%
\bibitem [{\citenamefont {Ba{\`u}}\ and\ \citenamefont
  {Marrazzo}(2024)}]{bauTheoryLocal$mathbbZ_2$2024}%
  \BibitemOpen
  \bibfield  {author} {\bibinfo {author} {\bibfnamefont {N.}~\bibnamefont
  {Ba{\`u}}}\ and\ \bibinfo {author} {\bibfnamefont {A.}~\bibnamefont
  {Marrazzo}},\ }\bibfield  {title} {\bibinfo {title} {Theory of local
  \$\textbraceleft\textbackslash
  mathbb\textbraceleft{{Z}}\textbraceright\textbraceright\_\textbraceleft
  2\textbraceright\$ topological markers for finite and periodic
  two-dimensional systems},\ }\href
  {https://doi.org/10.1103/PhysRevB.110.054203} {\bibfield  {journal} {\bibinfo
   {journal} {Physical Review B}\ }\textbf {\bibinfo {volume} {110}},\ \bibinfo
  {pages} {054203} (\bibinfo {year} {2024})}\BibitemShut {NoStop}%
\bibitem [{\citenamefont {Melo}\ \emph {et~al.}(2023)\citenamefont {Melo},
  \citenamefont {J{\'u}nior}, \citenamefont {Chen}, \citenamefont {Mondaini},\
  and\ \citenamefont {Paiva}}]{meloTopologicalMarkerApproach2023}%
  \BibitemOpen
  \bibfield  {author} {\bibinfo {author} {\bibfnamefont {P.~B.}\ \bibnamefont
  {Melo}}, \bibinfo {author} {\bibfnamefont {S.~A.~S.}\ \bibnamefont
  {J{\'u}nior}}, \bibinfo {author} {\bibfnamefont {W.}~\bibnamefont {Chen}},
  \bibinfo {author} {\bibfnamefont {R.}~\bibnamefont {Mondaini}},\ and\
  \bibinfo {author} {\bibfnamefont {T.}~\bibnamefont {Paiva}},\ }\bibfield
  {title} {\bibinfo {title} {Topological marker approach to an interacting
  su-schrieffer-heeger model},\ }\href
  {https://doi.org/10.1103/PhysRevB.108.195151} {\bibfield  {journal} {\bibinfo
   {journal} {Physical Review B}\ }\textbf {\bibinfo {volume} {108}},\ \bibinfo
  {pages} {195151} (\bibinfo {year} {2023})}\BibitemShut {NoStop}%
\bibitem [{\citenamefont {Hannukainen}\ \emph {et~al.}(2024)\citenamefont
  {Hannukainen}, \citenamefont {Mart{\'i}nez}, \citenamefont {Bardarson},\ and\
  \citenamefont {Klein~Kvorning}}]{hannukainenInteractingLocalTopological2024}%
  \BibitemOpen
  \bibfield  {author} {\bibinfo {author} {\bibfnamefont {J.~D.}\ \bibnamefont
  {Hannukainen}}, \bibinfo {author} {\bibfnamefont {M.~F.}\ \bibnamefont
  {Mart{\'i}nez}}, \bibinfo {author} {\bibfnamefont {J.~H.}\ \bibnamefont
  {Bardarson}},\ and\ \bibinfo {author} {\bibfnamefont {T.}~\bibnamefont
  {Klein~Kvorning}},\ }\bibfield  {title} {\bibinfo {title} {Interacting local
  topological markers: A one-particle density matrix approach for
  characterizing the topology of interacting and disordered states},\ }\href
  {https://doi.org/10.1103/PhysRevResearch.6.L032045} {\bibfield  {journal}
  {\bibinfo  {journal} {Physical Review Research}\ }\textbf {\bibinfo {volume}
  {6}},\ \bibinfo {pages} {L032045} (\bibinfo {year} {2024})}\BibitemShut
  {NoStop}%
\bibitem [{\citenamefont {He}\ \emph {et~al.}(2016)\citenamefont {He},
  \citenamefont {Wu}, \citenamefont {Meng},\ and\ \citenamefont
  {Lu}}]{heTopologicalInvariantsInteracting2016}%
  \BibitemOpen
  \bibfield  {author} {\bibinfo {author} {\bibfnamefont {Y.-Y.}\ \bibnamefont
  {He}}, \bibinfo {author} {\bibfnamefont {H.-Q.}\ \bibnamefont {Wu}}, \bibinfo
  {author} {\bibfnamefont {Z.~Y.}\ \bibnamefont {Meng}},\ and\ \bibinfo
  {author} {\bibfnamefont {Z.-Y.}\ \bibnamefont {Lu}},\ }\bibfield  {title}
  {\bibinfo {title} {Topological invariants for interacting topological
  insulators. {{II}}. {{Breakdown}} of single-particle green's function
  formalism},\ }\href {https://doi.org/10.1103/PhysRevB.93.195164} {\bibfield
  {journal} {\bibinfo  {journal} {Physical Review B}\ }\textbf {\bibinfo
  {volume} {93}},\ \bibinfo {pages} {195164} (\bibinfo {year}
  {2016})}\BibitemShut {NoStop}%
\bibitem [{\citenamefont {Mai}\ \emph {et~al.}(2024)\citenamefont {Mai},
  \citenamefont {Zhao}, \citenamefont {Maier}, \citenamefont {Bradlyn},\ and\
  \citenamefont {Phillips}}]{maiTopologicalPhaseTransition2024a}%
  \BibitemOpen
  \bibfield  {author} {\bibinfo {author} {\bibfnamefont {P.}~\bibnamefont
  {Mai}}, \bibinfo {author} {\bibfnamefont {J.}~\bibnamefont {Zhao}}, \bibinfo
  {author} {\bibfnamefont {T.~A.}\ \bibnamefont {Maier}}, \bibinfo {author}
  {\bibfnamefont {B.}~\bibnamefont {Bradlyn}},\ and\ \bibinfo {author}
  {\bibfnamefont {P.~W.}\ \bibnamefont {Phillips}},\ }\bibfield  {title}
  {\bibinfo {title} {Topological phase transition without single particle gap
  closing in strongly correlated systems},\ }\href
  {https://doi.org/10.1103/PhysRevB.110.075105} {\bibfield  {journal} {\bibinfo
   {journal} {Physical Review B}\ }\textbf {\bibinfo {volume} {110}},\ \bibinfo
  {pages} {075105} (\bibinfo {year} {2024})}\BibitemShut {NoStop}%
\bibitem [{\citenamefont {Trivedi}\ and\ \citenamefont
  {Randeria}(1995)}]{trivediDeviationsFermiliquidBehavior1995}%
  \BibitemOpen
  \bibfield  {author} {\bibinfo {author} {\bibfnamefont {N.}~\bibnamefont
  {Trivedi}}\ and\ \bibinfo {author} {\bibfnamefont {M.}~\bibnamefont
  {Randeria}},\ }\bibfield  {title} {\bibinfo {title} {Deviations from
  {{Fermi-Liquid Behavior}} above {{T}}{\textsubscript{c}} in {{2D Short
  Coherence Length Superconductors}}},\ }\href
  {https://doi.org/10.1103/PhysRevLett.75.312} {\bibfield  {journal} {\bibinfo
  {journal} {Physical Review Letters}\ }\textbf {\bibinfo {volume} {75}},\
  \bibinfo {pages} {312} (\bibinfo {year} {1995})}\BibitemShut {NoStop}%
\bibitem [{\citenamefont {Assaad}\ \emph {et~al.}(2013)\citenamefont {Assaad},
  \citenamefont {Bercx},\ and\ \citenamefont
  {Hohenadler}}]{assaadTopologicalInvariantQuantum2013}%
  \BibitemOpen
  \bibfield  {author} {\bibinfo {author} {\bibfnamefont {F.~F.}\ \bibnamefont
  {Assaad}}, \bibinfo {author} {\bibfnamefont {M.}~\bibnamefont {Bercx}},\ and\
  \bibinfo {author} {\bibfnamefont {M.}~\bibnamefont {Hohenadler}},\ }\bibfield
   {title} {\bibinfo {title} {Topological invariant and quantum spin models
  from magnetic {$\pi$} fluxes in correlated topological insulators},\ }\href
  {https://doi.org/10.1103/PhysRevX.3.011015} {\bibfield  {journal} {\bibinfo
  {journal} {Physical Review X}\ }\textbf {\bibinfo {volume} {3}},\ \bibinfo
  {pages} {011015} (\bibinfo {year} {2013})}\BibitemShut {NoStop}%
\bibitem [{\citenamefont {Gao}\ \emph {et~al.}(2022)\citenamefont {Gao},
  \citenamefont {Sun}, \citenamefont {Wan},\ and\ \citenamefont
  {Li}}]{gaoCompetitionQuantumAnomalous2022}%
  \BibitemOpen
  \bibfield  {author} {\bibinfo {author} {\bibfnamefont {X.}~\bibnamefont
  {Gao}}, \bibinfo {author} {\bibfnamefont {J.}~\bibnamefont {Sun}}, \bibinfo
  {author} {\bibfnamefont {X.}~\bibnamefont {Wan}},\ and\ \bibinfo {author}
  {\bibfnamefont {G.}~\bibnamefont {Li}},\ }\bibfield  {title} {\bibinfo
  {title} {Competition of quantum anomalous hall states and charge density wave
  in a correlated topological model},\ }\href
  {https://doi.org/10.1088/0256-307X/39/7/077101} {\bibfield  {journal}
  {\bibinfo  {journal} {Chinese Physics Letters}\ }\textbf {\bibinfo {volume}
  {39}},\ \bibinfo {pages} {077101} (\bibinfo {year} {2022})}\BibitemShut
  {NoStop}%
\bibitem [{\citenamefont {Lee}\ and\ \citenamefont
  {Kosterlitz}(1990)}]{leeNewNumericalMethod1990}%
  \BibitemOpen
  \bibfield  {author} {\bibinfo {author} {\bibfnamefont {J.}~\bibnamefont
  {Lee}}\ and\ \bibinfo {author} {\bibfnamefont {J.~M.}\ \bibnamefont
  {Kosterlitz}},\ }\bibfield  {title} {\bibinfo {title} {New numerical method
  to study phase transitions},\ }\href
  {https://doi.org/10.1103/PhysRevLett.65.137} {\bibfield  {journal} {\bibinfo
  {journal} {Physical Review Letters}\ }\textbf {\bibinfo {volume} {65}},\
  \bibinfo {pages} {137} (\bibinfo {year} {1990})}\BibitemShut {NoStop}%
\end{thebibliography}
\end{document}